\documentclass[reprint, aps, superscriptaddress, pra]{revtex4-2}
\usepackage{graphicx}
\usepackage{float}
\usepackage{amsmath}
\usepackage{amsfonts}
\usepackage{svg}
\usepackage{amssymb}
\usepackage{commath}
\usepackage{braket}
\usepackage{multirow}
\usepackage[utf8]{inputenc}
\usepackage[margin=1in]{geometry}
\usepackage{comment}
\usepackage{dcolumn}
\usepackage{bm}
\usepackage{upgreek}
\usepackage{xr-hyper}
\usepackage{hyperref}
\usepackage[capitalize]{cleveref}
\usepackage{siunitx}
\usepackage{xcolor}
\usepackage{hhline}
\makeatletter
\newcommand*{\addFileDependency}[1]{
  \typeout{(#1)}
  \@addtofilelist{#1}
  \IfFileExists{#1}{}{\typeout{No file #1.}}
}
\makeatother

\usepackage{tikz,xcolor,hyperref}

\definecolor{lime}{HTML}{A6CE39}
\DeclareRobustCommand{\orcidicon}{
	\begin{tikzpicture}
	\draw[lime, fill=lime] (0,0) 
	circle [radius=0.16] 
	node[white] {{\fontfamily{qag}\selectfont \tiny ID}};
	\draw[white, fill=white] (-0.0625,0.095) 
	circle [radius=0.007];
	\end{tikzpicture}
	\hspace{-2mm}
}
\foreach \x in {A, ..., Z}{\expandafter\xdef\csname orcid\x\endcsname{\noexpand\href{https://orcid.org/\csname orcidauthor\x\endcsname}
			{\noexpand\orcidicon}}
}

\begin{document}

\preprint{APS/123-QED}

\title{Setting the orientation of a device-coupled silicon colour centre}

\author{Michael Dobinson\orcidA{}}
\affiliation{Department of Physics, Simon Fraser University, Burnaby, British Columbia, Canada}
\affiliation{Photonic Inc., Coquitlam, British Columbia, Canada}
\author{Simon A. Meynell}
\affiliation{Department of Physics, Simon Fraser University, Burnaby, British Columbia, Canada}
\affiliation{Photonic Inc., Coquitlam, British Columbia, Canada}
\author{Felix Hufnagel}
\affiliation{Department of Physics, Simon Fraser University, Burnaby, British Columbia, Canada}
\affiliation{Photonic Inc., Coquitlam, British Columbia, Canada}
\author{Camille Bowness}
\affiliation{Department of Physics, Simon Fraser University, Burnaby, British Columbia, Canada}
\affiliation{Photonic Inc., Coquitlam, British Columbia, Canada}
\author{Nicholas Brunelle\orcidF{}}
\affiliation{Department of Physics, Simon Fraser University, Burnaby, British Columbia, Canada}
\affiliation{Photonic Inc., Coquitlam, British Columbia, Canada}
\author{Yihuang Xiong\orcidE{}}
\affiliation{Thayer School of Engineering, Dartmouth College, Hanover, NH, USA}
\author{Daniel Ellison}
\affiliation{Thayer School of Engineering, Dartmouth College, Hanover, NH, USA}
\author{Yizhi Zhu\orcidD{}}
\affiliation{Thayer School of Engineering, Dartmouth College, Hanover, NH, USA}
\affiliation{Department of Materials Science and NanoEngineering, Rice University, Houston, TX, USA}
\affiliation{Rice Advanced Materials Institute, Rice University, Houston, TX, USA}
\author{Walter W. Wasserman}
\affiliation{Photonic Inc., Coquitlam, British Columbia, Canada}
\author{Prasoon K. Shandilya}
\affiliation{Photonic Inc., Coquitlam, British Columbia, Canada}
\author{Gary Wolfowicz}
\affiliation{Photonic Inc., Coquitlam, British Columbia, Canada}
\author{Geoffroy Hautier\orcidC{}}
\affiliation{Thayer School of Engineering, Dartmouth College, Hanover, NH, USA}
\affiliation{Department of Materials Science and NanoEngineering, Rice University, Houston, TX, USA}
\affiliation{Rice Advanced Materials Institute, Rice University, Houston, TX, USA}
\author{Michael L.W. Thewalt}
\affiliation{Department of Physics, Simon Fraser University, Burnaby, British Columbia, Canada}
\affiliation{Photonic Inc., Coquitlam, British Columbia, Canada}
\author{Stephanie Simmons}
\affiliation{Department of Physics, Simon Fraser University, Burnaby, British Columbia, Canada}
\affiliation{Photonic Inc., Coquitlam, British Columbia, Canada}
\author{Daniel B. Higginbottom\orcidB{}}
\email{daniel\_higginbottom@sfu.ca}
\affiliation{Department of Physics, Simon Fraser University, Burnaby, British Columbia, Canada}
\affiliation{Photonic Inc., Coquitlam, British Columbia, Canada}

\date{\today}

\begin{abstract} 
Solid-state colour centres are promising spin-photon interfaces for integrated quantum technologies, but high-yield device integration remains challenging. Many prominent colour centres are anisotropic, with only a subset of configurations coupling efficiently to integrated devices. The silicon T centre has 24 possible orientations, and reported nanocavity devices have been selected with low yield from randomly oriented candidates. Here, we demonstrate two methods to reorient T centres: pulsed laser excitation and pulsed forward bias of an integrated p-i-n diode. We track the orientation by cryogenic photoluminescence excitation spectroscopy and hole-spin $g$-factor measurements. The T centre's hydrogen and carbon atoms both reconfigure, making all distinct optical transition dipole orientations accessible. Repeating the process until a well-coupled orientation is reached can increase device yield by up to a factor of six. These results establish a method for engineering the orientation of T centres post-fabrication.
\end{abstract}

\maketitle

\section{Introduction}
\label{sec:introduction}
Silicon is an established material platform for scalable quantum technologies and recently silicon colour centres have emerged as appealing single-photon sources and spin-photon interfaces~\cite{Sandholzer2026Single}. Colour centres in silicon can host long-lived spin qubits, emit in the low-loss optical telecommunications bands and integrate directly into silicon nanophotonic devices that increase the efficiency and fidelity of their optical interface~\cite{Higginbottom2022Optical, Deabreu2023waveguide,Johnston2024Cavity,Komza2024,Islam_2024_SingleTcentre,Lefaucher2026BrightSingle,Song2026Entanglement}. However, when multiple devices are networked in a photonic integrated circuit, the fabrication yield of performant devices with a desired defect orientation becomes critical. 

Colour centres break the translational symmetry of their host lattice creating a distinct local point symmetry. Where that symmetry is lower than the point symmetry of the host crystal, the centre can exist in several orientations, each with a distinct optical transition dipole and response to applied fields. This property is common to many of the leading colour centres: the diamond NV centre is $C_{3v}$ with its axis along one of the four $\langle 111 \rangle$ directions~\cite{Doherty2013}, group-IV split-vacancy SiV and SnV centres have $D_{3d}$ symmetry about the same four axes~\cite{Rogers2014, Bradac2019}, and the basal divacancies in 4H-SiC have $C_{1h}$ symmetry with three orientations about the $c$-axis~\cite{Magnusson2018Excitation}. As the optical transition dipole is fixed in the defect frame, the orientation sets its overlap with the optical mode of the device. This in turn limits the collection efficiency and achievable Purcell enhancement for a given waveguide or cavity. Similarly, the orientation fixes the projection of an applied magnetic field onto the anisotropic $g$ tensor, defining transition frequencies, optical cyclicity, and response to microwave controls~\cite{Sukachev2017, Wolfowicz2021}. As a result, controlling the orientation has received attention, including preferential alignment of NV centres during CVD growth on (111) surfaces~\cite{Michl2014Perfect}, selective formation of vacancies and divacancies in SiC~\cite{Lee2021Stability}, and femtosecond laser writing of oriented NV arrays~\cite{Klink2025Fabrication}. 

Prominent silicon colour centres including the G, W, and T centres are even more atomically complex. 
The T centre is a spin-photon interface that has been proposed for quantum networking applications, consisting of two carbon atoms and a hydrogen atom at a single substitutional site~\cite{Bergeron2020}. It emits in the low-loss telecommunications O-band, enabling long-distance transmission over optical fibre, and hosts a ground-state electron spin with a long coherence time~\cite{Bergeron2020}.
This atomic complexity underlies several advantages including an intrinsic spin register of up to three deterministically coupled and long-lived nuclear spin qubits~\cite{Bergeron2020}. The anisotropy of the hydrogen hyperfine coupling also permits a dephasing protection manifold, in which a choice of magnetic field direction causes the optically induced decoherence of the nuclear memory to vanish asymptotically~\cite{Brunelle2026SiliconT}. 

However, the T centre's monoclinic $C_{1h}$ symmetry gives rise to 24 orientations, consisting of 12 inversion-symmetric pairs which can be resolved optically~\cite{Clear2024optical}. At most two of the 12 pairs have an optical transition dipole aligned to the polarization of a single-mode waveguide.
Standard formation techniques~\cite{MacQuarrie2021Generating} distribute centres stochastically over all orientations, resulting in a limited yield of ideally aligned defects. Consequently, T centre nanophotonic devices featured in key results to date have been selected from numerous candidates with random orientations~\cite{Islam_2024_SingleTcentre, Johnston2024Cavity}. Relying on this stochastic yield poses a bottleneck to scaling T centre quantum technologies and motivates the search for methods to control a centre's orientation. Recent work on the silicon G centre has applied femtosecond laser pulses to convert the inactive A configuration to the optically active B configuration, theorized to be a result of relaxation following breaking of nearby C--H bonds~\cite{Jhuria2024ProgrammableQuantum}.

\begin{figure}
  \makebox[\linewidth][c]{\includegraphics[width=86mm]{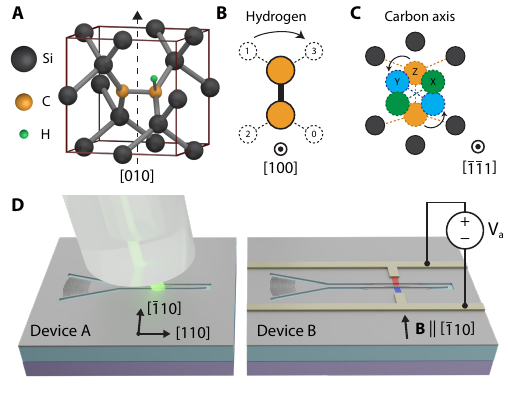}}%
  \caption{\textbf{Localized T centre reorientation.} (\textbf{A}) Chemical structure of the T centre in the $(z0)$ orientation, viewed along $[100]$, with the C--C axis along $[001]$. (\textbf{B}) C--H rotation between the four hydrogen sites, viewed along $[100]$. (\textbf{C}) C--C axis reorientation between $[100]$, $[010]$, and $[001]$ (X, Y, Z), viewed along $[\bar{1}\bar{1}1]$. (\textbf{D}) Illustration of reconfiguration by a pulsed laser (Device A) and an integrated p-i-n diode (Device B), with waveguides along $[110]$ and magnetic field applied along $[\bar{1}10]$.}
  \label{fig:introduction}
\end{figure}

Here, we introduce a method for in-situ reconfiguration of T centres in two types of integrated nanophotonic devices. We observe reconfiguration following both application of a pulsed laser and driving an integrated p-i-n diode, enabling reconfiguration into specific orientations.
Measurements of the hole spin $g$ factor ($g_\mathrm{h}$) provide a spectroscopic signature of the orientation ~\cite{Clear2024optical}. Evidence of both C--H and C--C axis reconfiguration indicates that all distinct optical dipole orientations are accessible. Analysis of repeated reconfiguration events yields additional kinetic evidence for the two reorientation pathways. A statistical analysis confirms that the observed configurations are mutually exclusive, and can be attributed to a single reconfiguring centre.

\section{Results}
\subsection{Reconfiguration protocol}
\label{sec:device_design}
We use pulsed photoluminescence excitation (PLE) spectroscopy to measure T centres reconfiguring in one-dimensional photonic crystal (PhC) nanocavity devices (Fig.~\ref{fig:introduction}D). Optical excitation and detection are performed through an on-chip grating coupler and optical fibre array. We present results from three devices on three separate chips. Further data for these devices, and measurements of an additional device on a fourth chip, are given in Supplementary Section~~\ref{supmat:additional_data}. Device A is a waveguide-coupled PhC cavity from the same chip as an earlier study of T centre spectral diffusion ~\cite{Bowness2025}. It is held below 350~mK in a dilution refrigerator. In Devices B and C, the PhC cavity is additionally integrated into lateral p-i-n diodes. Devices B and C are held at 2.5~K in a closed-cycle cryostat. Device C is from the same chip as two earlier studies of T centre electroluminescence and Stark tuning~\cite{Dobinson2025Electrically, Dobinson2026Stark}.

By applying sufficient optical or electrical power between PLE measurements, we cycle the T centres in these devices between recurring discrete configurations, each identified by the frequency and amplitude of its zero-phonon line (ZPL) in the PLE spectrum. Sufficient power can be produced with either (I) a pulsed green laser directed to the cavity centre or (II) by operating the p-i-n diode across the cavity in forward bias. Method I, `laser reconfiguration', is localized to a single cavity device. The chip is moved between measurements to position the nanophotonic cavity under an optical fibre with an approximate spot size of 20~$\upmu$m (Supplementary Section~\ref{supmat:laser_reorientation_position}). Method II, `diode reconfiguration', was performed across 504 devices wired in parallel. However, the geometry of the p-i-n diode localizes the effect to a 500~nm region across the optical cavity. Individually wired diodes would enable single-device reconfiguration. We apply a forward bias voltage of $V_a=7.2$~V (30.8~mA) for 60~s. The PLE spectrum is then measured 40~s after reducing the voltage to 0.9~V (560~$\upmu$A), a sub-turn-on value chosen to minimize the built-in potential.

\begin{figure}
  \makebox[\linewidth][c]{\includegraphics[width=86mm]{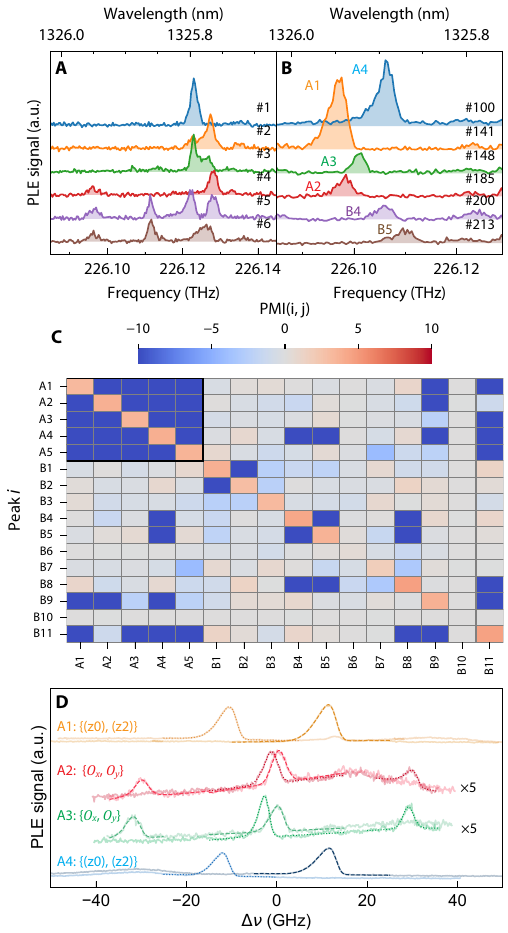}}%
  \caption{\textbf{Demonstration of reorientation.} PLE spectra following repeated reorientation trials on (\textbf{A}) Device A with the pulsed green laser and (\textbf{B}) Device B with the p-i-n diode. (\textbf{C}) Pointwise mutual information for the Device B peaks. The black outline marks the mutually exclusive set A1--A5. (\textbf{D}) Pump-probe PLE of peaks A1--A4 with a magnetic field of 1~T aligned along $[\bar{1}10]$.}
  \label{fig:reorientation_ple}
\end{figure}

Figure~\ref{fig:reorientation_ple} shows example spectra following repeated trials of laser reconfiguration on Device A (Fig.~\ref{fig:reorientation_ple}A) and diode reconfiguration on Device B (Fig.~\ref{fig:reorientation_ple}B). This process has been repeated with similar results on 22 unique devices across four measured chips. If a single T centre occupies only one configuration state over the duration of the PLE measurement, then the zero-phonon line (ZPL) emission spectrum for a given centre is restricted to a single peak. We observe a finite set of identifiable peaks that appear and disappear between reconfiguration attempts. This reconfiguration protocol can proceed until the desired spectral configuration is observed, increasing the yield of well-coupled, resonant, well-resolved T centres per cavity device. At cryogenic temperatures $<10$~K, we observe no spontaneous reconfiguration.

An identified PLE peak may disappear for several reasons, including blinking into a dark charge state (T$^-$), chemically dissociating, or forming a different defect (e.g. T centre hydrogenation \cite{Dhaliah2022}). Additionally, in cavity devices like these, a centre may appear dark if it is poorly coupled to the cavity, for example if it is Stark shifted off-resonance by a neighbouring charge trap, or if it reorients such that the optical transition dipole is misaligned from the cavity polarization.

We observe that repeated trials yield sets of mutually exclusive peaks and attribute these peaks to a single T centre transitioning between discrete states drawn from a set of possible configurations $O$. We quantify the mutual exclusivity of spectral peaks fitted and tracked across trials (see Methods) by their pointwise mutual information (PMI)
\begin{equation}
    \mathrm{PMI}(x;y)=\log_2\left(\frac{p(x, y)}{p(x)p(y)}\right) \,,
    \label{eq:pmi}
\end{equation}
where $x$ and $y$ are peak identifiers, $p(x)$ is the probability of occurrence within the sample, and $p(x,y)$ is the joint probability. Across 711 trials of the diode reconfiguration protocol on Device B, we identify a set of frequently recurring peaks (A1--A5) that are pairwise mutually exclusive ($\mathrm{PMI}=-\infty$ for every pair; Methods), outlined in Fig.~\ref{fig:reorientation_ple}C, indicating that they have never been observed together. Equivalent measurements of laser-driven reconfiguration can be found in Supplementary Section~~\ref{supmat:additional_data}. A set of several T centres alternating independently between bright and dark states is vanishingly unlikely to produce these mutually exclusive sets.

\subsection{Reorientation}

\begin{table}[tb]
    \centering
    \caption{\textbf{Summary of mutually exclusive peaks on Device B.} The measured peak centre position $\nu$, $g_\mathrm{h}$, possible orientation subsets~\cite{Clear2024optical}, and probability of occurrence $P_{\rm occ}$ ($N=711$) are listed for each peak. Uncertainties correspond to a $1\sigma$ interval.}
    \label{tab:gh_measurements}
    \begin{tabular}{c c c c c}
    \hline
        \# & $\nu$ (GHz) & $g_\mathrm{h}$ & Orient. & $P_{\rm occ}$\\
        \hline
        A1 & 226097.20 & 3.58(1) & $o_1\in\{(z0), (z2)\}$ & 0.107(12)\\
        A2 & 226098.57 & 2.14(7) & $o_2\in \{O_x, O_y\}$ & 0.073(10)\\
        A3 & 226101.64 & 2.24(2) & $o_3\in \{O_x, O_y\}$ & 0.091(11)\\
        A4 & 226106.75 & 3.65(2) & $o_4\in\{(z0), (z2)\}$ & 0.069(9)\\
        \hline
    \end{tabular}
\end{table}

The observed set of single centre configurations $O$ between trials may be due to a combination of local environment (e.g. neighbouring charge traps) and T centre configurations (e.g. orientation). However, we propose that the set $O$ corresponds to the complete set of optically resolvable orientations within a lattice site $\{o_1, o_2,...,o_{12}\}$. We label these orientations $(ij)$ following Ref.~\cite{Clear2024optical}, where $i\in\{x,y,z\}$ is the crystal axis along which the C--C bond lies and $j\in\{0,1,2,3\}$ the hydrogen site (Fig.~\ref{fig:introduction}A--C), with $z$ normal to the $(001)$ device layer. We denote $O_i\subset O$ as the four orientations with C--C axis $i$. For the TE-mode devices used here, oriented along $[110]$, $O_x$ and $O_y$ are equivalent by symmetry and coupling to the cavity mode is strongest for the $\{(z0),(z2)\}$ subset~\cite{Clear2024optical}. A local strain tensor $\boldsymbol{\varepsilon}$, due to the silicon oxide interface and device geometry, couples anisotropically to the centre and maps each orientation $o_i\in O$ to an optical transition frequency $\nu(o_i, \boldsymbol{\varepsilon})$. Additionally, the orientation determines the coupling to the optical mode, resulting in a normalized peak signal amplitude $A(o_i, \boldsymbol{\varepsilon})$. This model produces both the wavelength and amplitude behaviour of the observed PLE measurements. The largest mutually exclusive set we observe in a single device contains seven peaks within the twelve optically resolvable orientations (Device A; Supplementary Section~\ref{supmat:additional_data}). In some trials we observed tracked peaks which vanish without the appearance of a new correlated peak. This could be the result of the defect transitioning into an orientation which couples poorly to the cavity mode and appears dark.

To verify, we probe the possible orientational subsets of four mutually exclusive peaks on Device B (denoted A1--A4, chosen from a set of 5) by measuring their hole spin g factor $(g_\mathrm{h})$ under a 1~T magnetic field applied perpendicular to the waveguide ($\mathbf{B}\parallel[\bar{1}10]$). We extract $g_\mathrm{h}$ for each peak (Fig.~\ref{fig:reorientation_ple}D and Table~\ref{tab:gh_measurements}) by pump-probe PLE, which resolves the spin-selective optical transitions A--D for a single centre and determines the TX$_0$ splitting \cite{Higginbottom2022Optical}. We observe two distinct values of $g_\mathrm{h}$ that place peaks \{A1,A4\} and \{A2,A3\} in different orientational subsets. Peaks A1 and A4 are the brightest peaks observed over all trials which is consistent with their assignment to the \{(z0),(z2)\} subset. This measurement confirms unambiguously that the T centre can reorient during the reconfiguration protocol. We expect the C--H rotation (Fig.~\ref{fig:introduction}B) to have a much lower activation energy than a full C\nobreakdash--C rotation (Fig.~\ref{fig:introduction}C). In the following section, we provide further evidence that the 12 possible orientations dominate the set of possible configurations. 

\subsection{Kinetic and thermodynamic analysis}
The following kinetics measurements lead to three practical conclusions. First, reconfiguration is a stochastic process, with each trial re-sampling the orientation manifold with a probability that increases with pulse duration, until saturation. Second, there are two distinct processes at work, with distinct rates and power dependence. The power dependence is not captured by thermal activation over a single barrier. Finally, the observed rates are significantly higher than the modelled reorientation potential barriers (see \cref{sec:discussion}) suggest. The observed reorientation process may be mediated by neighbouring defects---not intrinsic to the T centre itself. We observe an order of magnitude difference in reorientation rate between devices B and C at comparable simulated temperatures, consistent with a material-dependent process.

\begin{figure}
  \makebox[\linewidth][c]{\includegraphics[width=86mm]{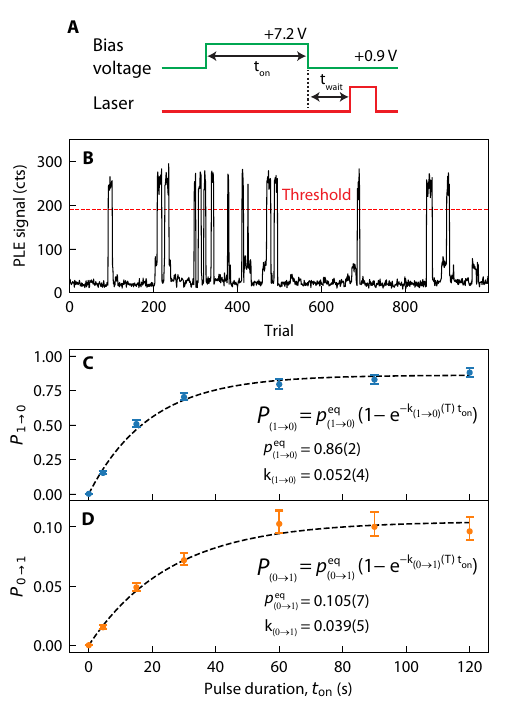}}%
  \caption{\textbf{Reorientation kinetics for peak A1 of Device B.} (\textbf{A}) Pulse sequence used for the reorientation kinetics measurements. The laser pulse represents a pulsed PLE measurement. (\textbf{B}) Telegraph signal for peak A1 with $t_\mathrm{on}=4.5$~s showing the first 1000 trials. Transition probability as a function of time for peak A1 with a $60\%$ duty cycle for (\textbf{C}) departures, $P_{(1\rightarrow0)}$, and (\textbf{D}) returns, $P_{(0\rightarrow1)}$. Error bars correspond to $\pm 1 \sigma$.}
  \label{fig:reorientation_sweeps}
\end{figure}

We extract the reconfiguration dynamics for peak A1 on Device B by monitoring the presence of a single spectral peak over repeated diode reconfiguration trials (Fig.~\ref{fig:reorientation_sweeps}). Following a short re-equilibration time, we probe the presence of peak A1 by resonant excitation, thresholding the signal to track the defect state as a binary telegraph signal (1: present, 0: absent), as shown in Fig.~\ref{fig:reorientation_sweeps}B. We extract the number of electrical pulses required to induce a departure ($1\rightarrow0$) or a return ($0\rightarrow1$), and determine the transition probabilities $P_{(1\rightarrow0)}$ and $P_{(0\rightarrow1)}$ . By sweeping the electrical pulse duration, we probe the transition probability as a function of time, shown in Fig.~\ref{fig:reorientation_sweeps}, C and D.

We model the reorientation as a thermally activated process in which the centre escapes its initial orientation over an activation barrier $E_a$ and relaxes into the manifold of available orientations. The long-time saturation of the departure probability is set by the thermodynamic equilibrium occupation of the orientational states; i.e. when the thermal energy exceeds the energy barriers between orientations, all 12 optically resolvable orientations become equally probable, and, in the degenerate case, the probability of having departed from the initial orientation approaches $p_{(1\rightarrow0)}^{\rm eq}=11/12$. The kinetics of this process are governed by the Arrhenius equation
\begin{equation}
    k(T)=\nu_0 \exp(-E_a/k_B T) \,,
    \label{eq:arrhenius}
\end{equation}
describing the rate $k$ at which the equilibrium is approached for an attempt frequency $\nu_0$ at temperature $T$.

For a pulse that drives the device for a time $t_{\rm on}$, the per-pulse departure probability is the cumulative probability 
\begin{equation}
    P_{(1\rightarrow0)}(t_\mathrm{on}) = p_{(1\rightarrow0)}^{\rm eq}\left(1-e^{-k_{(1\rightarrow0)}(T) t_{\rm on}}\right) 
    \label{eq:isothermal_rate_model}
\end{equation}
Repeated trials at a fixed duration follow a single geometric distribution. We fit the departure probability data of Fig.~\ref{fig:reorientation_sweeps}C to the isothermal rate model of Eq.~\eqref{eq:isothermal_rate_model} and find the departure probability saturates at $p_{(1\rightarrow0)}^{\rm eq}=0.86(2)$ with a reconfiguration rate of $k_{(1\rightarrow0)}=0.052(4)$~s$^{-1}$. The return probability (Fig.~\ref{fig:reorientation_sweeps}D) is also fitted to yield $p_{(0\rightarrow1)}^{\rm eq}=0.105(7)$ and $k_{(0\rightarrow1)}=0.039(5)$~s$^{-1}$. The fitted departure saturation value lies close to the expected value $11/12=0.91\bar{6}$ for full thermalization across all 12 orientations. The $\sim3\sigma$ deficit below this indicates that a non-uniform distribution is being accessed. Two possible mechanisms may produce this. Kinetically, incomplete equilibration over a higher C--C rotation barrier would bias the accessible configurations toward the initial C--C axis. Thermodynamically, strain may lift the degeneracy of the twelve orientations, so that the equilibrium occupation is non-uniform~\cite{Watkins1965}.  

To convert the measured rate into a physical barrier by Eq.~\eqref{eq:arrhenius}, the dissipated electrical power must be mapped to the local lattice temperature. We obtain this mapping from a time-dependent finite-element thermal model of the device, using the temperature dependent silicon material properties appropriate to the cryogenic operating regime. We map the dissipated power of $P_{\rm dev}\approx108~\upmu$W/device (Methods) at our operating point to find $T_{\rm max}=59$~K. Our model reaches steady-state, within 0.1~K, in $3.2~\upmu$s ($\tau_{\rm rise}=1.7$~ns) and, after turning off the drive, returns to base temperature in $2.0~\upmu$s ($\tau_{\rm fall}=0.69~\upmu$s), where $\tau_{\rm rise}$ and $\tau_{\rm fall}$ are the $1/e$ time constants of the transitions (Fig.~\ref{fig:comsol_sims_timedep}). These timescales are far shorter than the applied electrical pulse (4.5--120~s), validating the quasi steady-state assumption. 

A complementary measurement on Device C (Supplementary Section~\ref{supmat:power_sweep}), instead sweeps the drive power at a fixed 1~s pulse duration, mapping to a simulated peak temperature of 42.7--196~K. The departure and return transition rates are both poorly described by a single Arrhenius pathway with a phonon-scale attempt frequency, while a model with two pathways closely matches the data. The current-density dependence of the rate also excludes reconfiguration by a recombination-enhanced defect reaction~\cite{Weeks1975TheorySemiconductors} requiring two-carrier capture, which would scale quadratically with injected current density, and shows that single-carrier capture, scaling linearly, cannot be the sole mechanism (Supplementary Section~\ref{supmat:power_sweep}). As the dissipated power and temperature are coupled in this measurement, it cannot separate the activation energy from the attempt frequency, but it shows that the single-barrier picture used above is incomplete.

\begin{figure}
  \makebox[\linewidth][c]{\includegraphics[width=86mm]{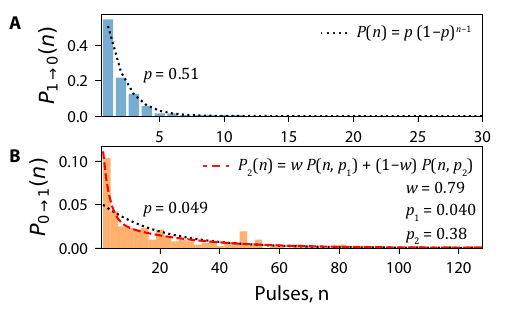}}%
  \caption{\textbf{Reorientation probability distributions for peak A1 of Device B.} Normalized (\textbf{A}) departure and (\textbf{B}) return probabilities as a function of pulse number for peak A1 with $t_\mathrm{on}=15$~s and a 60\% duty cycle. The departure probability is fit to a single geometric distribution (dotted black line). A single geometric fit and a two-component geometric mixture (red dashed line), corresponding to two distinct return rates, are shown for the return probability.}
  \label{fig:departure_return_probs}
\end{figure}

The pulse-duration sweep also reveals an asymmetry between the departure and return statistics. The departure transition ($1\rightarrow0$) follows a single geometric distribution for all pulse durations, indicating a single dominant escape rate  (Fig.~\ref{fig:departure_return_probs}A). In contrast, the return transition ($0\rightarrow1$) is not well-described by a single geometric distribution ($p<0.01$) for short pulse durations ($t_\mathrm{on}<60$~s) and instead is better described by a mixed geometric distribution with two components (Fig.~\ref{fig:departure_return_probs}B). This asymmetry arises because the `1' state is a single orientation while `0' is a macrostate of the 11 other orientations. Departure from the `1' state is rate-limited by a single lowest-energy barrier, while return from `0' samples a distribution of barrier heights, with higher barriers returning slowly and lower barriers quickly. As the driving time increases, the system spends more time at $T_{\rm max}$ and the system thermalizes more completely across the configuration space before cooling. The return rates from all originating states equalize and the return probability $P_{(0\rightarrow1)}$ collapses into a single geometric distribution.

\section{Discussion}
\label{sec:discussion}
In this work we have demonstrated two methods for controlling the orientation of the silicon T centre in-situ, by a pulsed laser or by pulsed forward bias of integrated p-i-n diodes. We tracked the device spectrum under repeated pulses and observed discrete, recurring sets of mutually exclusive spectral peaks that correspond to a single defect reconfiguring. We further observe that these configurations have distinct hole spin Land\'e g-factor $(g_\mathrm{h})$ corresponding to different T centre orientations, confirming reconfiguration of both the C--C and C--H bonds. We propose that both the pulsed laser and pulsed diode are locally driving reconfiguration in the device, allowing the T centres to overcome the potential barrier for reconfiguration and sample the full space of 12 available orientations. For a TE-mode waveguide like these devices, oriented along the $[110]$ direction, emitter-cavity coupling is maximized for the $\{(z0),(z2)\}$ orientational subset~\cite{Clear2024optical}. With this protocol, any of the ten remaining sub-optimal orientations can be transitioned into the optimally-coupled subset, which enables a $6\times$ increase in the yield of performant devices. 

By monitoring a single peak over repeated trials, we extract the reorientation probability as a function of driving time. The dependence on pulse duration is well described by an isothermal Arrhenius rate model, but the power sweep on Device C shows that a single thermally-activated pathway does not capture the full power dependence. However, these results do provide evidence for in-situ reorientation of the T centre across orientational states. At high electrical powers and long durations, the probability of transitioning out of the initial orientation saturates at $P_{(1\rightarrow 0)}=0.86(2)$. Localized hydrogen hopping alone (which samples from within either the $O_x$, $O_y$ or $O_z$ orientation subsets, but not across them) would produce a lower $P_{(1\rightarrow 0)}=\frac{3}{4}$. Moreover, we directly observe a centre moving from $O_z$ to $O_{x,y}$ and back, confirmed at field by measuring the $g_\mathrm{h}$. 

At short pulse times, the empirical return probability distribution, $P_{(0\rightarrow 1)}$, follows a mixed geometric distribution with two components, which implies a structural reconfiguration involving two processes with distinct potentials and rates that we attribute to rotation of the C--H and C--C bonds. 

The measured departure rate $k_{(1\rightarrow0)} = 0.052(4)$~s$^{-1}$ at $T_{\mathrm{max}} \approx 59$~K, and taking an attempt frequency based on the typical phonon frequency $\nu_0=10^{13}$~Hz~\cite{Brockhouse1959}, yields an apparent activation barrier of $E_{\rm app}\approx 168$~meV. Changes in phonon frequency from $10^{11}$--$10^{14}$~Hz result in a shifted $E_a$ from 144~meV to 179~meV due to the logarithmic response. Because we do not measure the device temperature directly, the simulated temperature $T_{\rm max}$ remains the dominant source of uncertainty. Previous work has shown that Fourier law thermal modelling can underestimate the temperature rise in device layers thinner than the phonon mean free path, with measurements of doped SOI structures exceeding predictions by 60\%~\cite{Sverdrup2001a}, suggesting that the approach used here underestimates the device temperature. 

Using density functional theory (DFT), we have computed the energy barrier for hydrogen hopping on the T centre. The lowest barrier is computed at 694~meV for a migration on the same carbon and 2.47~eV for a migration to another carbon (Supplementary Section~\ref{supmat:dft}). Even the lowest barrier is significantly higher in energy indicating that this process cannot explain the reorientation observed experimentally. We suggest that more complex processes for instance involving the migration of a silicon vacancy next to the T centre to facilitate its rotation could be involved.

Additional reconfiguration mechanisms may be present alongside reorientation. However, the transition statistics constrain their contribution. Any additional reversible channel adds microstates to the `0' macrostate and, for comparable state energies, would drive the saturation of $P_{(1\to 0)}$ towards unity. The measured $p_{(1\rightarrow0)}^{\rm eq}=0.86(2)$ lies below $11/12$, so the data require no microstates beyond the 12 orientations, though channels populated only transiently during the pulse cannot be excluded. We discuss additional mechanisms including perturbation of the local charge environment by injected carriers, quenching by charge state conversion or field ionization, and structural channels such as dissociation or hydrogen passivation in Supplementary Section~\ref{supmat:alternative_mechanisms}.

The protocols that we demonstrate here achieve in-situ reorientation of T centres and can be used to prepare devices in a chosen, well-coupled orientation sequentially or in parallel across a photonic chip, achieving an increase in yield of up to a factor of six from orientation alone, with further gains possible by selecting among multiple centres within a cavity. This addresses the `orientation problem' for T centre devices. Built on the silicon nanophotonic platform, these devices can be readily integrated with the structures necessary for scalable quantum technologies, including microwave control~\cite{Photonic2024, Song2026Entanglement}. Laser reorientation requires no additional on-chip components, and could be performed efficiently with an array of dedicated fibres positioned directly above the cavity. The diode devices used here are either related in their design (Device B) or identical (Device C) to devices previously used to perform T centre electron spin initialization and spectral tuning~\cite{Dobinson2025Electrically, Dobinson2026Stark}. With the capability to operate in each of these modes, they are a versatile component for silicon colour centre quantum technologies.

\section*{Materials and Methods}
\subsection*{Fabrication}
Three types of devices were used in this work. Device A consists of a grating coupler for optical excitation and collection as well as a full-etch ridge waveguide hosting a 1-D PhC cavity to enhance the emission rate of coupled T centres by the Purcell effect. Device B also has a grating coupler and a cavity, but uses a shallow-etched rib waveguide and has the addition of a p-i-n diode formed across the cavity. Device C is a full-etch ridge waveguide with a 1-D PhC cavity and a lateral p-i-n diode formed along the waveguide, as described in Ref.~\cite{Dobinson2025Electrically}. The three devices were fabricated on three separate high-resistivity (100) silicon-on-insulator (SOI) chips with a 220~nm device layer.

The chip which hosts Device A is the same as described in Ref.~\cite{Bowness2025}. Device A has a quadratically tapered L0 nanobeam cavity. The three chips generate T centres in float-zone $p$-type SOI using the multistage implantation and annealing process of MacQuarrie et al.~\cite{MacQuarrie2021Generating}, with photonic devices patterned by etching with masks defined by electron-beam lithography.

Separate chips host Devices B and C, with diode-integrated devices, with masked implantation of the P$^+$, B$^+$, and H$^+$ dopants~\cite{Day2024, MacQuarrie2021Generating}. A titanium-aluminum bilayer was used for electrical connections, and an electric field was applied by the p-i-n diode (Fig.~\ref{fig:introduction}D) with intrinsic region widths of 500~nm and $12.5~\upmu$m for Device B and C, respectively. The shallow-etch rib waveguide design of Device B was used to allow electrical contacts to be placed on either side of the rib, perpendicular to the waveguide.

The three device geometries use a grating coupler designed for the ZPL of the T centre to optically couple to an 8.0$^{\circ}$ angle-polished quartz v-groove fibre array (FiberTech Optica) positioned above.

\subsection*{Experimental setup and PLE spectroscopy}
Measurements of the devices used for laser reconfiguration (Device A) were performed in a dilution refrigerator (Bluefors LD400) at a mixing chamber temperature below 350~mK. Measurements of the devices used for diode reconfiguration (Devices B and C) were performed in a closed-cycle helium cryostat (ICE Oxford) at a base temperature of 2.5~K. In both systems, the devices were mounted on a three-axis piezo nanopositioner stack (Attocube ANPx101/ANPz101) inside the cryostat for alignment of the fibre array to the devices. The sample space of the closed-cycle system was filled with helium exchange gas to a static pressure of 650~mbar at room temperature (19~mbar at 2.5~K).

Resonant excitation for Device B was provided by a continuously tuneable laser (Toptica CTL 1320) stabilized to a wavemeter (Bristol 871A-NIR). The laser was pulsed using a booster optical amplifier (Thorlabs BOA1017P) followed by an amplitude electro-optic modulator (Exail MXER1300-LN-10) with an automatic bias controller (iXblue MBC-DG-LAB). PLE spectra were acquired by pulsed resonant excitation and time-gated detection using an acousto-optic modulator (Aerodiode 1310-AOM-1). Each excitation pulse of 300~ns was followed by a $1.1~\upmu$s detection window with repetition period of $1.5~\upmu$s. The excitation power at the input of the fibre array was $\sim500$~nW. The laser was stepped in increments of 2.5~pm with an integration time of 2~s. Emission was collected through the same grating coupler and fibre, separated by a fibre circulator, and detected by a superconducting nanowire single-photon detector (Photonspot) with a detection efficiency of 90\% and a dark count rate of 8~cps. Photon counts were recorded by a time tagger (IDQ ID900). Device C used a similar optical setup with 100~ns excitation pulses, a $1.8~\upmu$s detection window, a $0.9~\upmu$s background window, a repetition period of $3~\upmu$s, and excitation power of $\sim300$~nW. The PLE signal was taken as the counts in the signal window minus twice the background window.

Electrical connections to the chips hosting Devices B and C were made through the 42 SWG Constantan cryostat wiring loom running from the room-temperature feedthrough to the sample stage, with copper wiring to the PCB where Al wirebonds connect to the chip. The series resistance of the wiring for Devices B and C were $175.9$ and $238~\Omega$ at 2.5~K, respectively, over which a large fraction of the input power was dissipated.

For the pump-probe PLE measurements used to extract the hole spin g-factor $g_\mathrm{h}$, a two-colour scheme was employed: a pump laser (Nanoplus) was used to initialize the spin state by optical pumping while a probe laser (Toptica) was used for read out. An external magnetic field of 1~T was applied along the $[\bar{1}10]$ crystal direction using the internal superconducting magnet. 

\subsection*{In-situ reorientation protocol}
Reconfiguration between orientations involves atomic structural changes, such as rotation of the C--H bond or reorientation of the C--C axis. Other structural modifications, such as defect decomposition or capture of an additional hydrogen atom to form (H--C--C--H)$_{\mathrm{Si}}$~\cite{Dhaliah2022}, are expected to yield structures which are not optically active at the T centre ZPL frequency. 

The T centre exhibits strong anisotropy in its optical transition dipole, permanent electric dipole, deformation potential, and hole spin $g$-tensor~\cite{Clear2024optical}. These parameters dictate a centre's coupling to optical modes, electric fields, local strain fields, and applied magnetic fields. We can use these properties as unique optical signatures. By monitoring for the presence or absence of a spectral peak at a specific frequency and measuring its $g_\mathrm{h}$, we can probe the reorientation of single T centres into a different orientational subset.

\noindent\textbf{Method I, laser reconfiguration:} A 520~nm pulsed laser (Thorlabs NPL52C) was used with a 129~ns pulse width on a 40~$\mu$s period for 20~s on Device A. The reorientation laser was combined in the same fibre as the resonant laser immediately before the fibre array using a fibre polarization combiner (Thorlabs PFC1310A). The attenuation between the reorientation laser and the output of the fibre array was measured at room temperature to be 0.0316. The laser power at the device was calculated to be 5.88~nJ/pulse, using the measured attenuation and the manufacturer's specified output power of 186~nJ/pulse.

\noindent\textbf{Method II, diode reconfiguration:} Reorientation was driven by forward-biasing the integrated p-i-n diode, which delivers localized Joule heating and injects carriers into the intrinsic region of the device where the T centres reside. Electrical pulses were applied using a source-measure unit (Keithley 2400).

\textit{Spectroscopic reconfiguration measurements (Device B).} A forward-bias voltage of $V_a=7.2$~V (30.8~mA) was applied to the bus of 504 parallel p-i-n diodes for a duration of 60~s. Following the electrical pulse, the voltage was reduced to a sub-turn-on holding value of 0.9~V (560~$\upmu$A) to minimize the built-in electric field across the intrinsic region while the device re-equilibrated. The total power (222~mW) is dissipated, in part, over the internal constantan wiring ($167$~mW) with the remainder ($55$~mW) being delivered to the devices, resulting in a per-device dissipation of $P_{\rm dev} \approx 108~\upmu$W. The electrical power dissipated in the device was calculated assuming equal dissipation across all 504 parallel devices. PLE measurements began 40~s after the voltage reduction to allow thermal relaxation to the base temperature.

\textit{Kinetic sweep measurements (Device B).} The pulse duration was varied from 4.5~s to 120~s at a fixed duty cycle of 60\% ($t_\mathrm{wait}=3$--$80$~s, Table~\ref{tab:kinetics_metrics}), with all other conditions identical to those described above. The duty cycle was defined as the fraction of time the voltage was held at the forward-bias value within each pulse period.

The departure ($1\!\rightarrow\!0$) and return ($0\!\rightarrow\!1$) transition probabilities were extracted per pulse duration by tracking the binary telegraph signal over repeated trials at each duration setting (Table~\ref{tab:kinetics_metrics}). The signal, integrated over 2~s, was thresholded to determine whether the monitored spectral peak was present (state `1') or absent (state `0') following each trial. The signal threshold was set to 80\% of the peak value when present, averaged over all trials, 189~counts for peak A1 on Device B. The number of pulses, $n$, spent in each state before a transition is geometrically distributed with the per-pulse transition probability $P$, estimated by maximum likelihood as $P=1/\langle n\rangle$. Its bias and uncertainty were estimated by parametric bootstrap, with the bias-corrected $P$ reported and the 95\% bootstrap interval scaled to show the $\pm1\sigma$ error bars. The two-component geometric mixture of the return times (Fig.~\ref{fig:departure_return_probs}B) was fitted by expectation-maximization, with uncertainties from the Fisher information.

\textit{Power sweep (Device C).} Pulses of $t_\mathrm{on}=1$~s were applied to a bus of 25 parallel diodes at $V_a=3.3-10$~V with $t_\mathrm{wait}=5$~s (1~s at 10.0~V). The per-device power is calculated as with Device B, with a wiring resistance of $238~\Omega$, ranging from $83~\upmu$W (4.0~V) to 1.92~mW (10.0V). The signal was integrated for 1~s (0.1~s at 10.0~V) and peak A4 at 1325.463~nm was tracked with a threshold of 200~counts (20~counts at 10.0~V). No transition occurred in 4691 trials at 3.3~V ($T_\mathrm{max}=29$~K). This point was excluded from the fits and the undriven state ($P=0$ at $T=2.5$~K) was used as the low-temperature null point. Probabilities and uncertainties were estimated as for Device B.

\begin{table}[h]
    \centering
    \caption{\textbf{Summary of parameters for the p-i-n diode reorientation kinetics measurements on peak A1 of Device B.} Electrical pulse time $t_\mathrm{on}$, wait time $t_\mathrm{wait}$, total dissipated power $P$, dissipated power per device $P_{\rm dev}$ total number of pulses spanned by completed transitions $N$ (pulses after the final transition of each run are excluded), and number of departure ($n_{\rm dep}$) and return ($n_{\rm ret}$) events. The voltage applied for all trials was 7.2~V during $t_\mathrm{on}$ and 0.9~V during $t_\mathrm{wait}$.}
    \label{tab:kinetics_metrics}
    \begin{tabular}{c c c c c c c}
    \hline
        $t_\mathrm{on}$ (s)  & $t_\mathrm{wait}$ (s) & $P$ (mW) & $P_{\rm dev}$ ($\upmu$W) & $N$ & $n_{\rm dep}$ & $n_{\rm ret}$ \\
        \hline
        4.5 & 3 & 221.8 & 108.7 & 7661 & 107 & 107\\
        15 & 10 & 223.0 & 107.5 & 4566 & 206 & 205 \\
        30 & 20 & 222.9 & 107.5 & 2831 & 185 & 186\\
        60 & 40 & 223.0 & 107.5 & 1319 & 121 & 121\\
        90 & 60 & 221.5 & 109.0 & 1075 & 98 & 97\\
        120 & 80 & 221.6 & 108.9 & 1083 & 96 & 95\\
        \hline
    \end{tabular}
\end{table}

\subsection*{Thermalization modelling}
Joule heating in Devices B and C was simulated using COMSOL Multiphysics (v6.4) with the `Heat Transfer in Solids' interface, solved in both stationary and time-dependent studies. A full description of the Device B model, its boundary conditions, and its limitations is given in Supplementary Section~\ref{supmat:comsol_sims}. Device C was modelled with the same framework, adapted to its geometry. The essential features of the model are summarized here.

The device array was approximated as an infinite periodic grid by simulating a single unit cell with periodic conditions ($\Delta T=0$) on the lateral X and Y boundaries. The bottom of the silicon handle was treated as a Dirichlet boundary condition, with a nominal temperature of 3.3~K during the diode reconfiguration protocol of Device B (2.5~K for Device C). Thermal contact at the Si/SiO$_2$ interfaces was modelled as thin resistive layers with the conductance calculated using the diffuse mismatch model~\cite{Swartz1989}. The thermal conductance of the device layer silicon was treated anisotropically, using the treatment of Asheghi et al.~\cite{Asheghi1998} for the full-height and partially-etched silicon layers. The in-plane thermal conductivity in the rib waveguide was treated with the rough rod model of Klitsner et al.~\cite{Klitsner1988}. The boundary at the step junction between the partially-etched and full-height silicon was treated as a thermal ballistic constriction-expansion resistance following Spence and Moore~\cite{Spence2022}. The heating was applied to the intrinsic region of the device as a volumetric heat source with the per-device power dissipation. Temperature dependent material properties appropriate for the cryogenic regime were used throughout (Table~\ref{tab:comsol-properties}). The simulation domain was meshed using a swept prism mesh using a fine triangular mesh in the plane of the device layer.

\subsection*{Peak tracking}
Photoluminescence excitation (PLE) spectra for Device B were analyzed using a blind peak-finding and model-fitting pipeline applied to a set of 711 individual scans. The same pipeline ran on Devices A (173 scans), C (1179 scans), and D (100 scans). For each scan, spectral peaks were detected and fit jointly rather than independently: candidate peak positions were first identified with a multi-scale matched-filter search spanning sub-GHz to tens-of-GHz linewidths, screened with a linear least-squares pass, and then fit simultaneously, together with a linear background, using nonlinear least squares. Each line was modelled as an asymmetric Gaussian-Lorentzian-product profile with a single skew parameter~\cite{Stancik2008}, restricted to a predominantly red-tailed asymmetry due to the T centre's quadratic Stark shift. The peaks retained for each scan were determined adaptively via a procedure that pruned statistically insignificant peaks (via leave-one-out likelihood comparison), searched the fit residuals for missed peaks, merged closely spaced peaks that were better explained as a single skewed line, and removed narrow spurious components embedded within the cores of much brighter, wider lines. 

Peaks recurring across scans were then grouped into distinct spectral lines using density-based clustering (HDBSCAN) on standardized peak features (centre frequency, linewidth, and log-amplitude), with feature weights and minimum cluster size chosen by Bayesian hyperparameter optimization (500 trials, Tree-structured Parzen Estimator) to maximize a physically motivated objective: the product of (i) cluster homogeneity, defined as the ratio of each cluster's expected centre scatter (from fit uncertainty) to its observed scatter; (ii) the square root of coverage (one minus the noise fraction); and (iii) a steep penalty on violations of a cannot-link constraint requiring that a single scan contribute at most one peak to any one line. This constraint was enforced after clustering by recursively splitting clusters with excess same-scan duplication, then re-merging clusters whose centres, linewidths, and amplitude distributions were statistically compatible and whose merger did not reintroduce same-scan violations, and finally demoting any residual same-scan duplicate to the cluster member nearest the centroid. Broad ($>10$ GHz) and narrow lines were clustered separately to accommodate their different degrees of centre wander.

Each line was checked visually by comparing the mean spectrum of the scans in which it was detected with that of scans in which it was absent (Figs.~\ref{fig:cluster_spectra_device_a},~\ref{fig:cluster_spectra_device_b},~\ref{fig:cluster_spectra_device_c}, and~\ref{fig:cluster_spectra_device_d}). Lines whose feature at zero detuning did not differ between the two means were attributed to fitting artifacts and removed (2, 4, 19 and 4 lines for Devices A--D, respectively) and three pairs of broad peaks on Device C with indistinguishable spectra were merged. For each resulting line, the binary per-scan presence was derived directly from clusters. From these, pairwise co-occurrence statistics and the PMI of Eq.~\eqref{eq:pmi} were computed across all scans. Lines were grouped into maximal sets of pairwise mutual exclusivity. 

Claude Opus 4.8 (Anthropic) was used between June and August 2026 to help template and organize the Python scripts for the PLE peak-fitting, tracking, and clustering pipeline and the reorientation-kinetics analysis. All core analysis functions were reviewed by the authors, and pipeline outputs were validated against the raw spectra and telegraph data. No AI tools were used to generate data, figures, or images.

\subsection*{DFT methods}
All the first-principles simulations are performed using Vienna Ab-initio Simulation Package (VASP)~\cite{Kresse1996EfficientSet,Kresse1996EfficiencySet} with the projector augmented wave (PAW) method~\cite{Blochl1994ProjectorMethod}. The electronic structures are computed with spin-polarized Perdew-Burke-Ernzerhof (PBE) functional. The T centre is simulated in a 218-atom supercell. 520~eV cutoff energies were applied for the plane-wave basis and only the $\Gamma$ point was used to sample the Brillouin zone. The T centre structure is optimized at a fixed volume until the ionic forces are smaller than 0.01~eV/\AA. To simulate the reorientation barriers, we applied the climbing image nudged elastic band method~\cite{Henkelman2000APaths}. A series of images are used to sample the path, and the reaction path is optimized until the forces are smaller than 0.02 eV/\AA.

\bibliography{references_mendeley}

\section*{Acknowledgements}
We thank the Integrated Photonics team at Photonic Inc. for their contributions to the design and fabrication of the silicon chips presented in this work. This work was supported by the Natural Sciences and Engineering Research Council of Canada (NSERC), the New Frontiers in Research Fund (NFRF), the Canada Research Chairs program (CRC), the Canada Foundation for Innovation (CFI), the B.C. Knowledge Development Fund (BCKDF), the Quantum Information Science program at the Canadian Institute for Advanced Research (CIFAR), and Photonic Inc. The first principles computations were supported by the U.S. Department of Energy, Office of Science, Basic Energy Sciences in Quantum Information Science under Award Number DE-SC0022289. The work used resources of the National Energy Research Scientific Computing Center, a DOE Office of Science User Facility supported by the Office of Science of the U.S. Department of Energy under Contract No. DE-AC02-05CH11231 using NERSC Award BES-ERCAP0020966. S.A.M. acknowledges support from NSERC Postdoctoral Fellowship 571590123. F.H. acknowledges support from NSERC PDF - 599491 - 2025. S.S. is supported by the Arthur B. McDonald Fellowship.

\section*{Author Contributions}
Conceptualization: G.W., M.D., G.H., S.S., and D.B.H. Methodology: M.D., S.A.M., and D.B.H. Device design: W.W.W and P.K.S. Software: M.D., S.A.M, and C.B. Experimental analysis: M.D. DFT analysis: Y.X., D.E., Y.Z., and G.H. Investigation: M.D., S.A.M., F.H., C.B., N.B., Y.X., D.E., G.W., W.W.W., and P.K.S. Visualization: M.D., S.A.M., and Y.X. Supervision: G.H., M.L.W.T., S.S., and D.B.H. Writing—original draft: M.D., Y.X., and D.B.H. Writing—review \& editing: All authors.

\section*{Competing Interests}
M.D., S.A.M., F.H., C.B., N.B., W.W.W., P.K.S., G.W., M.L.W.T., S.S, and D.B.H are current or recent employees of and/or have a financial interest in Photonic Inc., a quantum technology company. The other authors declare no competing interests.

\section*{Data, code and materials availability}
The data that support this work are available from the corresponding author upon reasonable request.


\onecolumngrid
\vfill
\clearpage

\renewcommand{\thefigure}{S\arabic{figure}}
\setcounter{figure}{0}
\setcounter{section}{0}
\setcounter{subsection}{0}
\vspace*{3cm}
\pagenumbering{gobble}
\begin{center}
\begin{minipage}{.8\textwidth}
\centering
\Huge{Supplementary Materials for ``Setting the orientation of a device-coupled silicon colour centre''}
\end{minipage} 

\vspace{1.5cm}

\begin{minipage}{.9\textwidth}
\centering
\Large M. Dobinson$^{1,2}$, S. A. Meynell$^{1,2}$, F. Hufnagel$^{1,2}$, C. Bowness$^{1,2}$, N. Brunelle$^{1,2}$, Y. Xiong$^{3}$, D. Ellison$^{3}$, Y. Zhu$^{3,4,5}$, W. W. Wasserman$^{2}$, P. K. Shandilya$^{2}$, G. Wolfowicz$^{2}$, G. Hautier$^{3,4,5}$, M. L. W. Thewalt$^{1,2}$, S. Simmons$^{1,2}$, D. B. Higginbottom$^{1,2\dagger}$
\end{minipage} 

\vspace{1.5cm}

\begin{minipage}{.7\textwidth}
\centering
\large$^1$Department of Physics, Simon Fraser University, Burnaby, British Columbia, Canada \vspace{0.2cm}

$^2$Photonic Inc., Coquitlam, British Columbia, Canada \vspace{0.2cm}

$^3$Thayer School of Engineering, Dartmouth College, Hanover, NH, USA \vspace{0.2cm}

$^4$Department of Materials Science and NanoEngineering, Rice University, Houston, TX, USA \vspace{0.2cm}

$^5$Rice Advanced Materials Institute, Rice University, Houston, TX, USA \vspace{1cm}

$^{\dagger}$Corresponding author. Email: \href{mailto:daniel_higginbottom@sfu.ca}{daniel\_higginbottom@sfu.ca} 
\end{minipage}

\end{center}

\normalsize
\clearpage

\pagenumbering{arabic}

\clearpage
\section{Thermal Simulations}
\label{supmat:comsol_sims}
A finite-element thermal model (COMSOL Multiphysics v6.4) of the device was used to estimate the local lattice temperature for the power applied to the device. This section describes the model, its assumptions, and the sensitivity of the extracted temperature to those assumptions.\\

\noindent\textbf{Geometry and unit cell.} The 504 p-i-n diode devices are wired in parallel and are nominally identical, laid out on a grid with a pitch of $50\times 120~\upmu$m. Rather than meshing the full array, we simulate a single unit cell of one pitch in each lateral direction and impose periodic ($\Delta T=0$) boundary conditions on the four lateral boundaries. This is equivalent to assuming that every device dissipates the same power and that no net lateral heat flows between neighbouring cells. The cell reproduces the layer stack of the SOI chip, the shallow-etch rib waveguide device, and the metal traces.\\

\noindent\textbf{Boundary conditions and heat paths.} The following heat paths out of the device are represented:
\begin{enumerate}
    \item \textbf{Conduction through handle.} The bottom face of the silicon handle is treated with a fixed temperature (Dirichlet) boundary condition of $T=3.3$~K, the nominal temperature reported for the duty cycle used in the main text during the reorientation protocol, reported by the sample stage thermometer.  
    \item \textbf{Kapitza resistance at the interfaces.} The device layer and BOX interface as well as the BOX and handle interface have thermal resistances calculated using the diffuse mismatch model~\cite{Swartz1989}. The diffuse mismatch model was selected to evaluate an upper bound of the device temperature, due to the higher resistance when compared to the acoustic mismatch model. 
\end{enumerate}

\noindent\textbf{Material properties.} All temperature-dependent properties used in the COMSOL model apply interpolation functions to a given table. Silicon in the device layer is treated as anisotropic with the in-plane components computed from a phonon mean-free-path model. The cross-plane component uses the properties of bulk silicon, as the sub-micron vertical path is assumed to add negligible resistance next to the lateral constriction around the source.

\newcolumntype{L}{>{\raggedright\arraybackslash}X}

\begin{table}[htbp]
  \centering
  \caption{\textbf{Temperature-dependent material properties.} The properties, their notation, where they are applied, and their literature source are listed.}
  \label{tab:comsol-properties}
  \footnotesize
  \begin{tabular}{l p{5cm} l p{5cm} p{4cm}}
    \hline
    No. & Property & Parameter & Applied to & Source \\
    \hline
    1 & Heat capacity, Si
      & $c_{\rm p,Si}$
      & All silicon domains
      & $T>10$~K: \cite{Desai1986}; $T<10$~K: Debye $T^3$ \\
    2 & Thermal conductivity, Bulk Si
      & $\kappa_{\rm Si}$
      & Handle; cross-plane ($z$) component of all device-layer materials
      & $T<50$~K: \cite{Holland1963}; $T \ge 50$~K: \cite{GlassbrennerSlack1964} Table~I\\
    3 & Thermal conductivity, Si, in-plane, outer slabs
      & $\kappa_{\perp, \rm Device}$
      & Full-thickness slabs
      & \cite{Asheghi1998}, grey kinetic model with Fuchs--Sondheimer suppression \\
    4 & Thermal conductivity, Si, in-plane, etched arms
      & $\kappa_{\perp, \rm SE}$
      & Shallow-etch regions
      & \cite{Asheghi1998}, as above\\
    5 & Thermal conductivity, Si, heated rib
      & $\kappa_{\rm rib}$
      & Rib waveguide
      & \cite{Klitsner1988}, rough-rod result\\
    6 & Thermal conductivity, SiO$_2$
      & $\kappa_{\rm SiO_2}$
      & Buried oxide
      & $T<30$~K:~\cite{Zeller1971}; $T>30$~K:~\cite{Cahill1987}\\
    7 & Heat capacity, SiO$_2$
      & $c_{\rm p, SiO_2}$
      & Buried oxide
      & $2.3<T<19$~K: \cite{Flubacher1959}; $T \ge 50$\,K: \cite{Richet1982} Table~12\\
    8 & Boundary conductance, Si/SiO$_2$ 
      & $h_{\rm Si-SiO_2}$
      & Both SOI oxide interfaces, as a thermal contact (equivalent thin
        resistive layer)
      & \cite{Swartz1989}, diffuse mismatch model  \\
    9 & Ballistic step resistance
      & $R''$
      & Thickness-step thermal contact
      & \cite{Spence2022}, Sharvin resistance \\
    \hline
  \end{tabular}
\end{table}

\begin{table}[htbp]
  \centering
  \caption{\textbf{Constants entering the phonon-transport calculations.} These constants generate the property tables in Table~\ref{tab:comsol-properties}.}
  \label{tab:comsol-constants}
  \footnotesize
  \begin{tabular}{l p{4cm} p{5cm} c p{3cm}}
    \hline
    Symbol & Value & Used in & Property no. & Source \\
    \hline
    \multicolumn{5}{@{}l}{\itshape Bulk spectral model, $T < 50$\,K} \\[2pt]
    $v_L$, $v_T$
      & 8480, 5860~\unit{\meter\per\second}
      & Branch group velocities, Debye velocity, DMM flux
      & 2
      & \cite{Holland1963}, Table~II \\
    $v_T(\omega > \omega_1)$
      & 2000~\unit{\meter\per\second}
      & Dispersive TA branch
      & 2
      & \cite{Holland1963}, Table~II \\
    $v_s$
      & 6400~\unit{\meter\per\second}
      & Boundary rate $v_s/(FL)$
      & 2
      & \cite{Holland1963}, Eq.~(14) \\
    $L$, $F$
      & 7.16\,mm, 0.8
      & Specimen size and geometry factor
      & 2
      & \cite{Holland1963}, Table~II \\
    $\theta_1$, $\theta_2$, $\theta_3$
      & 180, 210, 570\,K
      & Branch integration limits
      & 2
      & \cite{Holland1963}, Table~II \\
    $A$
      & $1.32 \times 10^{-45}$\,s$^{3}$
      & Isotope scattering, $A\omega^4$
      & 2
      & \cite{Holland1963} \\
    $B_T$, $B_{TU}$, $B_L$
      & $9.3 \times 10^{-13}$\,K$^{-1}$,
        $5.5 \times 10^{-18}$\,s,
        $2.0 \times 10^{-24}$\,s\,K$^{-3}$
      & Umklapp / normal scattering rates
      & 2
      & \cite{Holland1963}, Table~II \\[8pt]
    \hline
    \multicolumn{5}{@{}l}{\itshape Grey kinetic model,
      $\kappa = C v \Lambda / 3$} \\[2pt]
    $v$
      & 6375\,m\,s$^{-1}$
      & Debye velocity, $3/v^3 = 1/v_L^3 + 2/v_T^3$
      & 3--5, 9
      & Derived from $v_L$, $v_T$ above \\
    $\theta_D$
      & 698.9\,K
      & Debye heat capacity $C(T)$
      & 3--5, 9
      & Derived, $\theta_D = \hbar v (6\pi^2 n)^{1/3} / k_B$ \\
    $B$, $C$, $D$
      & $2.8 \times 10^{-19}$\,s\,K$^{-1}$, 140\,K,
        $1.32 \times 10^{-45}$\,s$^{3}$
      & Intrinsic mean free path (umklapp $+$ isotope)
      & 3, 4
      & \cite{Jeong2012} \\
    $\Lambda_{\mathrm{cut}}$
      & $22.25~\upmu$m
      & In-plane cutoff (arms, outer slabs)
      & 3, 4
      & Device B geometry \\
    $p$
      & 0
      & Fuchs--Sondheimer specularity
      & 3, 4
      & \cite{Asheghi1998}, Eq.~(6), assumed fully diffuse \\
    $\Lambda_{\mathrm{rib}}$
      & $\min(w, t) = 200$\,nm
      & Rib mean free path
      & 5
      & \cite{Klitsner1988} \\[8pt]
    \hline
    \multicolumn{5}{@{}l}{\itshape Diffuse mismatch model} \\[2pt]
    $v_L$, $v_T$ (SiO$_2$)
      & 5953, 3743\,m\,s$^{-1}$
      & Transmission probability
      & 8
      & \cite{McSkimin1953} \\
    $\alpha(\mathrm{Si} \rightarrow \mathrm{SiO_2})$
      & 0.702
      & Computed from the velocities above
      & 8
      & \cite{Swartz1989} \\
    \hline
  \end{tabular}
\end{table}

\noindent\textbf{Mesh, solver, and convergence.} The domain was meshed with a swept prism mesh using a fine triangular mesh in the plane of the device layer swept vertically through the stack so that the partially-etched slab and the full-height rib are each resolved by several elements through their thickness, and progressively coarsened towards the handle. The studies were solved with the PARDISO solver and time-dependent studies used a maximum time step short enough to resolve the transient rise.\\

\begin{figure}[h]
  \makebox[\linewidth][c]{\includegraphics{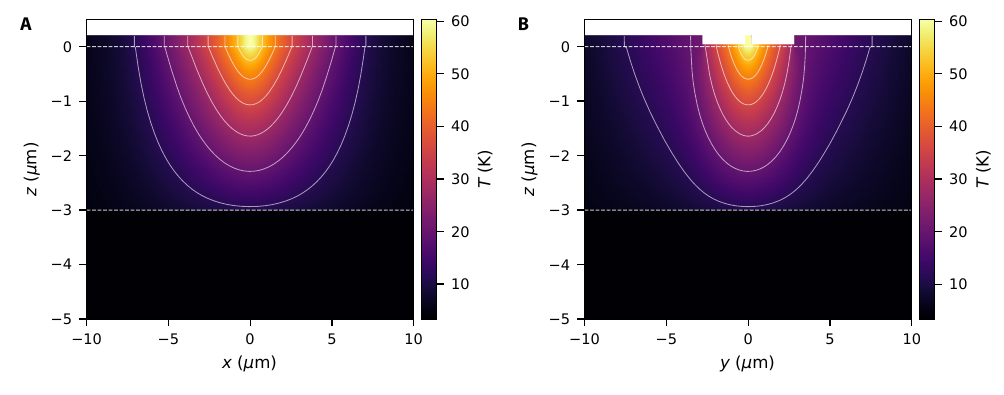}}%
  \caption{\textbf{Simulated steady-state temperature of Device B at $108~\upmu$W per device.} Cross-sections through the centre of the intrinsic region, (\textbf{A}) along the waveguide (XZ plane) and (\textbf{B}) across the waveguide (YZ plane). X, Y, and Z correspond to the $[110]$, $[\bar{1}10]$, and $[001]$ crystal axes, respectively. Dashed lines mark the buried oxide boundaries.}
  \label{fig:comsol_cuts}
\end{figure}

\noindent\textbf{Results.} At the operating point of the spectroscopic measurements, $108~\upmu$W per device, the stationary solution gives a peak device layer temperature of $T_{\rm max}=59$~K (Fig.~\ref{fig:comsol_cuts}). The temperature is maximal at the intrinsic region and falls off rapidly. The largest contribution to the temperature rise is the lateral spreading resistance of the thin silicon device layer between the intrinsic region and the surrounding chip.

\begin{figure}[h]
  \makebox[\linewidth][c]{\includegraphics[width=150mm]{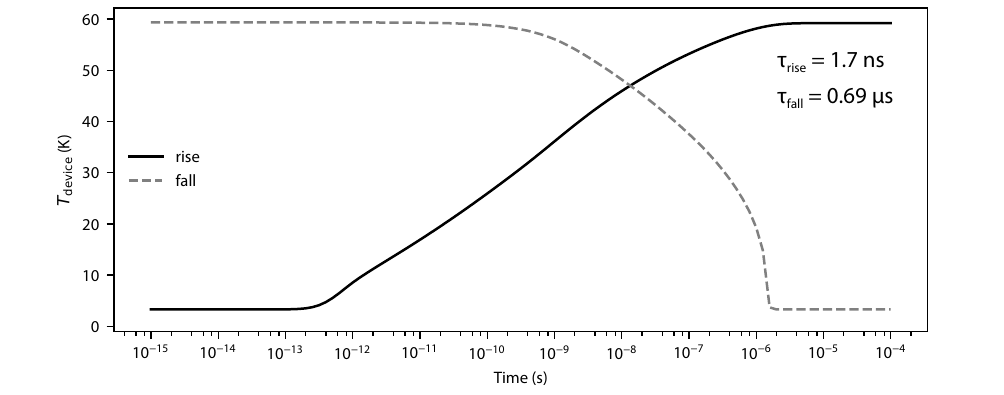}}%
  \caption{\textbf{Simulated temperature transients at the middle of Device B.} Solid line: rise after a $108~\upmu$W drive is switched on at $t=0$, starting from 3.3~K. Dashed line: fall after the drive is switched off from steady state. $\tau_\mathrm{rise}$ and $\tau_\mathrm{fall}$ are the times to complete the change to within $1/e$.}
  \label{fig:comsol_sims_timedep}
\end{figure}
\clearpage

\section{DFT}
\label{supmat:dft}
\begin{figure}[h]
  \makebox[\linewidth][c]{\includegraphics[width=150mm]{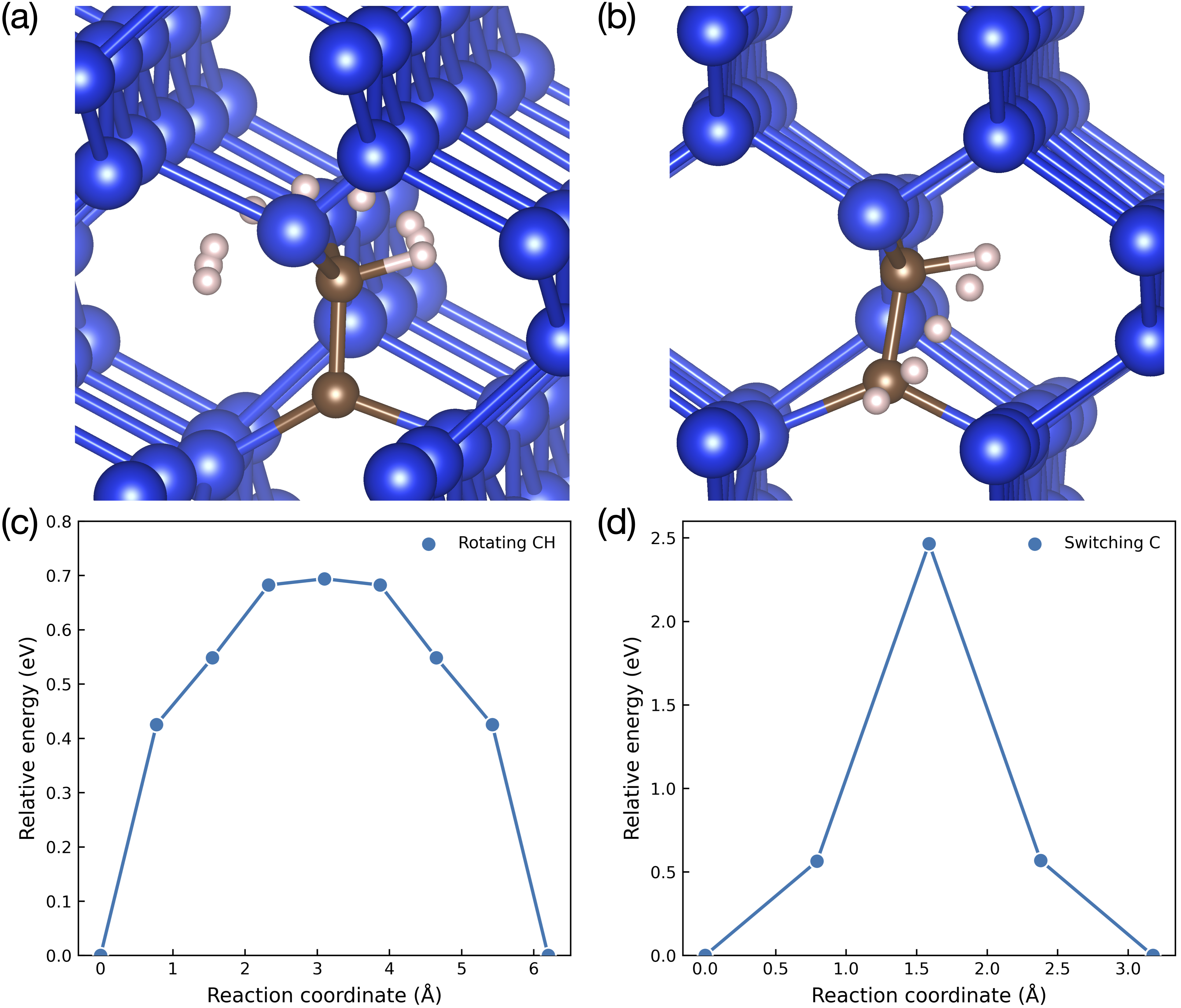}}%
  \caption{\textbf{Reorientation paths that are simulated using CI-NEB method.} The paths are shown in (\textbf{A}) and (\textbf{B}), and the corresponding energy profiles are shown in (\textbf{C}) and (\textbf{D}), respectively. For illustration purpose, only hydrogen paths are overlaid. The reorientation through CH rotating where the H stayed on the same C has a barrier of 694~meV, and the hydrogen hopping through switching carbon has a barrier of 2.47~eV.}
  \label{fig:dft}
\end{figure}

The T centre reorientation can occur through either full (C--C--H) reorientation or hydrogen hopping, and it is expected that the former can have significantly higher energy barrier to overcome. Therefore, we focused on the hydrogen hopping mechanism and proposed two potential pathways: reorientation through rotating CH or hopping through switching carbons, as shown in Fig.~\ref{fig:dft} (A and B, respectively). We found that rotating C--H has a reaction barrier of 694~meV which is significantly lower than the carbon-switching pathway with a barrier of 2.47~eV. Our results indicate that rotating C--H could be the most relevant path for the T centre reorientation. 

\clearpage

\section{Probability Distributions}
\label{supmat:prob_dist}
\begin{figure}[h]
  \makebox[\linewidth][c]{\includegraphics{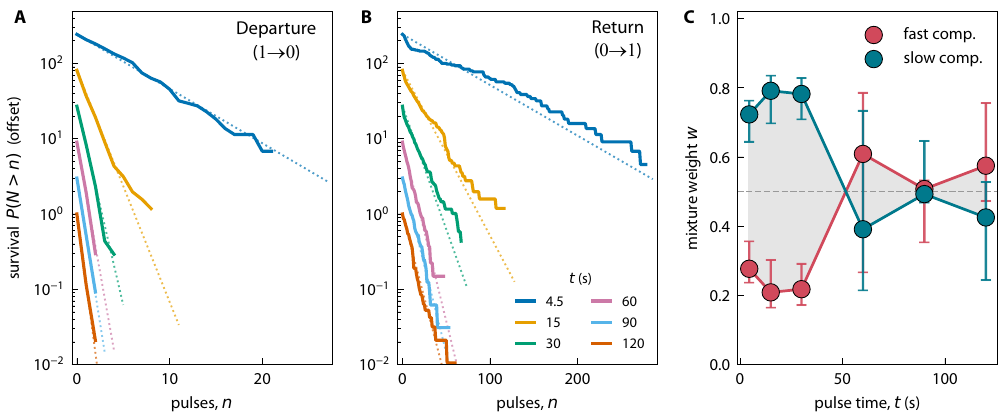}}%
  \caption{\textbf{Transition statistics versus pulse duration for peak A1 of Device B.} Survival functions $P(N>n)$, the probability that (\textbf{A}) no departure or (\textbf{B}) no return has occurred after $n$ pulses, for each $t_\mathrm{on}$ listed in the legend. Curves are offset vertically. Dotted lines are single geometric fits. (\textbf{C}) Weights of the slow $(w)$ and fast $(1-w)$ components of a two-component geometric fit to the returns, versus $t_\mathrm{on}$. Error bars correspond to $\pm 1 \sigma$. For $t_\mathrm{on}\ge60$~s the two-component model is over-parameterized and the weights approach 0.5 (dashed line) with large uncertainties.}
  \label{fig:reorientation_pmf_mixture}
\end{figure}

The return transition statistics for peak A1 of Device B showed a change in character between short and long pulse durations. As described in the main text, at short durations ($t_\mathrm{on}<60$~s) the transition statistics were not well-described by a single geometric distribution, while for longer durations ($t_\mathrm{on}\ge60$~s) the transition statistics followed a single geometric distribution. Figure~\ref{fig:reorientation_pmf_mixture} shows the departure and return transition statistics as a survival probability (solid lines) and compares them to a single geometric distribution (dotted lines), with the relative weighting for the distribution components shown in Fig.~\ref{fig:reorientation_pmf_mixture}C for the return transition. The relative weighting converges to $\sim0.5$ at long durations, with the large uncertainties arising as the model becomes over-parameterized.

\clearpage

\section{Power Sweep}
\label{supmat:power_sweep}
This section details a power sweep performed on Device C, with the mapping between power and temperature for this geometry produced using the same finite-element framework used for Device B (Supplementary Section~\ref{supmat:comsol_sims}). The kinetic measurements of the main text sweep the duration of the drive pulse at fixed power. This complementary experiment sweeps the power at fixed duration and provides an additional test of the thermally activated picture. If reorientation is thermally activated with a single dominant barrier, the transition probability should rise with the delivered power, saturating in a similar manner once the temperature is sufficient for the orientational manifold to equilibrate at the peak temperature.

These measurements were performed on a separate chip of full-etch ridge waveguide devices (Device C), which has a p-i-n diode formed along the waveguide (the device described in Ref.~\cite{Dobinson2025Electrically}). The dissipated power was controlled by setting the voltage applied to the diode. The bias was set from $V_a=3.3$ to 10.0~V across the bus of 25 parallel diodes, with a fixed pulse duration of $t_\mathrm{on}=1$~s and a delay of $t_\mathrm{wait}=5$~s between pulses, apart from the 10.0~V point which used a delay of $t_\mathrm{wait}=1$~s. No transition was observed at 3.3~V ($T_\mathrm{max}=29$~K, $N=4691$) and it was excluded from the fits. This range maps to a per-device dissipation of $83~\upmu$W to 1.92~mW and a simulated peak temperature $T_\mathrm{max}$ of 42.7--196~K.

\begin{figure}[h]
  \makebox[\linewidth][c]{\includegraphics{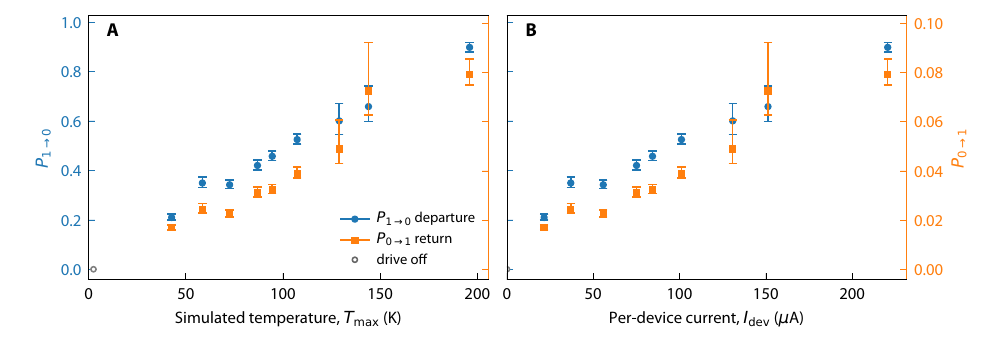}}%
  \caption{\textbf{Reorientation probabilities versus drive power for peak A4 of Device C.} Electrical pulses of duration $t_\mathrm{on}=1$~s were applied to the device at bias voltages from $V_a=4.0$ to 10.0~V, with a delay of $t_\mathrm{wait}=5$~s between pulses. Departure probability $P_{1\rightarrow 0}$ (blue) and return probability $P_{0\rightarrow 1}$ (orange) plotted as a function of (\textbf{A}) simulated maximum temperature and (\textbf{B}) per-device current. Error bars correspond to $\pm 1 \sigma$.}
  \label{fig:power_sweep}
\end{figure}

At each power setting, a single spectral peak was tracked over repeated trials, in the same manner as described in the main text. Intervals in which the SNSPD was restarting were removed from the log. In runs where the laser stepped over several lines, samples saturated by detector latching were discarded before thresholding. No reconfiguration was observed with zero applied bias ($V_a=0$~V), fixing the low-temperature side of the fits below. The results are shown in Fig.~\ref{fig:power_sweep}.

Each measurement reports a per-pulse transition probability for a fixed on-time $t_{\rm on}=1$~s, with the single-barrier models taking the same form as Eq.~\eqref{eq:isothermal_rate_model} in the main text. For a single pathway:
\begin{equation}
    P(T) = A\left[1 - e^{-k_1(T)\,t_\mathrm{on}}\right]
    \label{eq:one_barrier_model}
\end{equation}

\noindent and, for pathways from two sub-populations with independent rates and relative weight $w$:

\begin{equation}
    P(T) = A\left[1 - w\,e^{-k_1(T)\,t_\mathrm{on}} - (1-w)\,e^{-k_2(T)\,t_\mathrm{on}}\right]
    \label{eq:two_barrier_model}
\end{equation}

\noindent with the pathways having temperature-dependent rates given by:

\begin{equation}
    k_i(T) = \nu_i\,e^{-E_{\mathrm{a},i}/k_B T}
    \label{eq:pathway_rate}
\end{equation}

\begin{figure}[h]
  \makebox[\linewidth][c]{\includegraphics{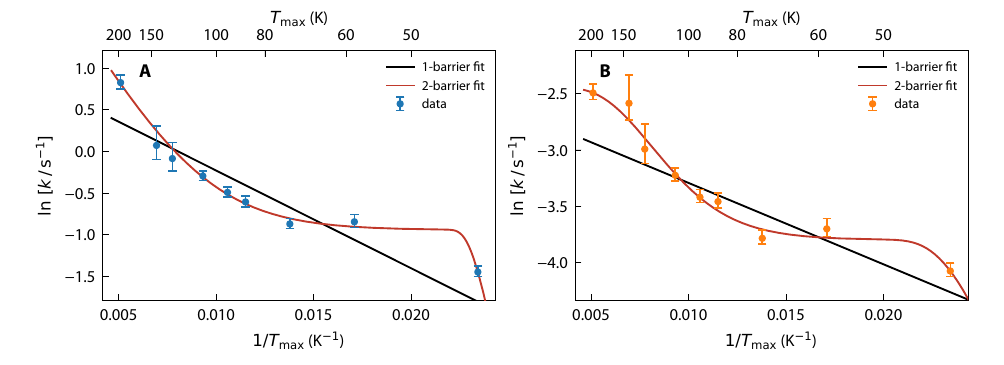}}%
  \caption{\textbf{Departure and return probabilities fitted to Arrhenius models for peak A4 of Device C on $\ln(k)$ vs. $1/T$ axes.} The transition rates for the one- and two-barrier models are computed by inverting Eq.~\eqref{eq:one_barrier_model} and Eq.~\eqref{eq:two_barrier_model}, respectively, using the power sweep and simulated temperature of Fig.~\ref{fig:power_sweep}A. Logarithm of the (\textbf{A}) departure and (\textbf{B}) return rates vs. inverse simulated maximum temperature. Error bars correspond to $\pm 1 \sigma$. Solid lines are one-barrier (black) and two-barrier (red) fits to the data.} 
  \label{fig:deviceC_departure_fit_lnk}
\end{figure}

Figure~\ref{fig:deviceC_departure_fit_lnk} shows the transitions fitted to both models, with the fitted parameters reported in Table~\ref{tab:arrhenius_rate_parameters}. The single-barrier model is rejected for both departure and return transitions. The fitted attempt frequencies are far below the phonon scale assumed in the main text, with $\nu_1=3(4)$~Hz and $0.08^\dagger$~Hz for the departure and return transitions, respectively. Adding a second pathway reproduces the plateau at intermediate temperatures and reduces $\chi^2_\nu$ to approximately 1 for both, but the six-parameter model is weakly constrained by the nine data points. The barrier heights and attempt frequencies from these fits should not be given high confidence. Power dissipation in the diode also injects free carriers, which offers a further candidate mechanism, recombination-enhanced defect reaction (REDR)~\cite{Weeks1975TheorySemiconductors}. This mechanism is tested below by the current-density dependence.

\begin{table}[htpb]
    \centering
    \caption{\textbf{Extracted parameters for the departure and return rates for the power sweep on peak A4 of Device C using one- and two-barrier Arrhenius models.} For the one-barrier models, parameters correspond to $E_a$ and $\nu$ in the $E_{a,1}$ and $\nu_1$ columns respectively. $^\dagger$ indicates a parameter that is unconstrained by the data, at a fit bound, or derived from bounded parameters.}
    \label{tab:arrhenius_rate_parameters}
    \setlength{\tabcolsep}{4pt}
    \begin{tabular}{ll ccc ccc cc}
        \hline
        \textbf{Proc.} & \textbf{Model} & $A$ & $w$ & $E_{a,1}$ & $E_{a,2}$ & $\nu_1$ & $\nu_2$ & $\chi^2_{\nu}$ & AIC \\
        & & & & (meV) & (meV) & (Hz) & (Hz) & & \\
        \hline
        Dep. 
        & 1-Bar. & $1^\dagger$ & -- & $10(4)$ & -- & $3(4)$ & -- & 18.3 & 31.5 \\
        & 2-Bar. & $1^\dagger$ & $0.68^\dagger$ & $34^\dagger$ & $110^\dagger$ & $14^\dagger$ & $1.1 \times 10^{13\,\dagger}$ & 0.8 & 1.1 \\
        Ret. 
        & 1-Bar. & $1^\dagger$ & -- & $6(6)$ & -- & $0.08^\dagger$ & -- & 8.5 & 23.9 \\
        & 2-Bar. & $0.08(1)$ & $0.73(6)$ & $43(15)$ & $43^\dagger$ & $35(63)$ & $1.8 \times 10^{5\,\dagger}$ & 1.2 & 4.5 \\
        \hline
    \end{tabular}
\end{table}

\subsection{Current density fit}
\begin{figure}[h]
  \makebox[\linewidth][c]{\includegraphics{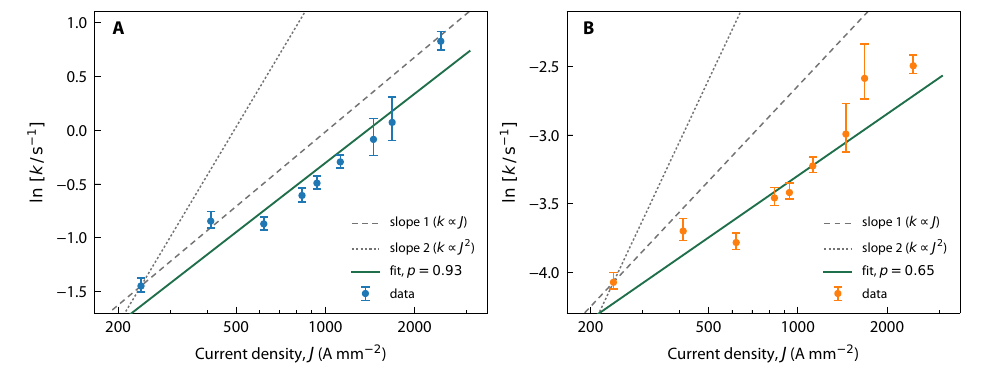}}%
  \caption{\textbf{Reorientation rate versus current density for peak A4 of Device C.} The transition rates for the one or two-barrier models are computed by inverting Eq.~\eqref{eq:one_barrier_model} or Eq.~\eqref{eq:two_barrier_model}, respectively, using the power sweep and current density of Fig.~\ref{fig:power_sweep}B. Logarithm of the (\textbf{A}) departure and (\textbf{B}) return rates vs. the current density $J$. Grey lines show slopes of 1 (dashed) and 2 (dotted), corresponding to the scaling for single- and two-carrier capture mechanisms. Error bars correspond to $\pm 1 \sigma$. Green lines show the fitted exponent $p$.}
  \label{fig:deviceC_current_density_loglog}
\end{figure}

Recombination-enhanced defect reactions~\cite{Weeks1975TheorySemiconductors} would occur proportional to the carrier-capture rate. For independent single-carrier capture events this would be approximately linear in current density, while a process requiring two captures within the relaxation time would scale quadratically. We can rule out two-carrier capture completely and see that single-carrier capture cannot be the only mechanism from the power sweep data in Fig.~\ref{fig:deviceC_current_density_loglog}.

The current density $J$ is the per-device current divided by the cross-section of the intrinsic region. The rate vs. current density data are fitted with a free prefactor and exponent following $k=aJ^p$ (green line). Representative slopes for single-carrier capture with $k=a J$ (dashed grey line) and two-carrier capture with $k=aJ^2$ (dotted grey line) are shown. The fitted exponents are closer to linear than quadratic in $J$, with $p=0.93(21)$ ($\chi^2_\nu=7.8$) and $p=0.65(31)$ ($\chi^2_\nu=4.6$) for the departure and return rates, respectively. A power law fit does not fully reproduce the shape of the data; neither a purely current-density nor a purely thermally-driven rate is a complete description.

\clearpage

\section{Laser reorientation vs. position}
\label{supmat:laser_reorientation_position}
Laser reconfiguration is useful for preparing the orientation of a centre only if it can be localized to a single device. The mechanism for reconfiguration can also be probed by quantifying how localized the effect is. We therefore measured the reconfiguration probability as a function of position on the device. 

The dependence of reconfiguration on the laser position was evaluated by performing the reconfiguration protocol at six positions along the device. All positions are quoted as a displacement $d$ along the waveguide axis from the brightest point of the grating coupler reflection, which serves as a reproducible reference point. The nanopositioners were operated in open-loop mode by calibrating the step sizes using the reflected optical signal from the grating couplers and the known $90~\upmu$m device spacing. The distance between devices was measured to be 2120 steps, resulting in a conversion factor of 42.45~nm/step.

At each position the laser reconfiguration protocol was applied and a PLE spectrum was acquired. This was repeated for $N$ trials (Table~\ref{tab:laser_annealing_pos}). Reconfiguration was scored as observed at a given position if any tracked spectral peak departed or returned within the set of measurements at that laser position. Reconfiguration was observed only at $d=29.7~\upmu$m and $d=45.0~\upmu$m. At the four remaining positions, no reconfiguration event was seen in any trial. With no events in $N$ trials the reconfiguration probability per trial is bounded above by $3/N$ at 95\% confidence, giving the limits listed in Table~\ref{tab:laser_annealing_pos}. The strongest of these is $P_r < 0.032$ at $d=52.6~\upmu$m. As the trial counts for the null positions are modest, these bounds constrain the probability rather than excluding it outright.

The active reconfiguration region is confined to a window on the order of $20~\upmu$m centred near $d\approx 37~\upmu$m and is consistent with the position of the cavity centre along the waveguide. Reconfiguration is driven by direct illumination of the device region and displacing the spot by $\sim15~\upmu$m from the active region is sufficient to suppress the effect. This localization allows individual devices to be prepared sequentially without disturbing neighbouring devices.

\begin{table}[h]
    \centering
    \caption{\textbf{Summary of parameters for the laser reorientation spatial dependence measurements on Device A.} Number of steps $n_{step}$, calculated distance from the grating coupler $d$, total number of trials $N$. $P_r$ is the reconfiguration probability per trial. For positions at which no reconfiguration was observed, the value is the 95\% upper confidence limit $3/N$ from the rule of three.}
    \label{tab:laser_annealing_pos}
    \begin{tabular}{c c c c c}
    \hline
        $n_{step}$ & $d$ ($\upmu$m) & $N$ & Reoriented? & $P_{r}$ \\
        \hline
        340 & 14.4 & 22 & No & $<0.14$\\
        520 & 22.1 & 54 & No & $<0.056$\\
        700 & 29.7 & 173 & Yes & \\
        1060 & 45.0 & 56 & Yes & \\
        1240 & 52.6 & 93 & No & $<0.032$\\
        1420 & 60.3 & 83 & No & $<0.036$\\
        \hline
    \end{tabular}
\end{table}

\clearpage
\section{Additional reconfiguration data}
\label{supmat:additional_data}
The reconfiguration protocol was applied to devices across four chips, with two chips using the laser reconfiguration protocol (Devices A and D) and two using the diode protocol (Devices B and C). This section presents the analysis for the complete dataset.

\begin{figure}[h]
  \makebox[\linewidth][c]{\includegraphics{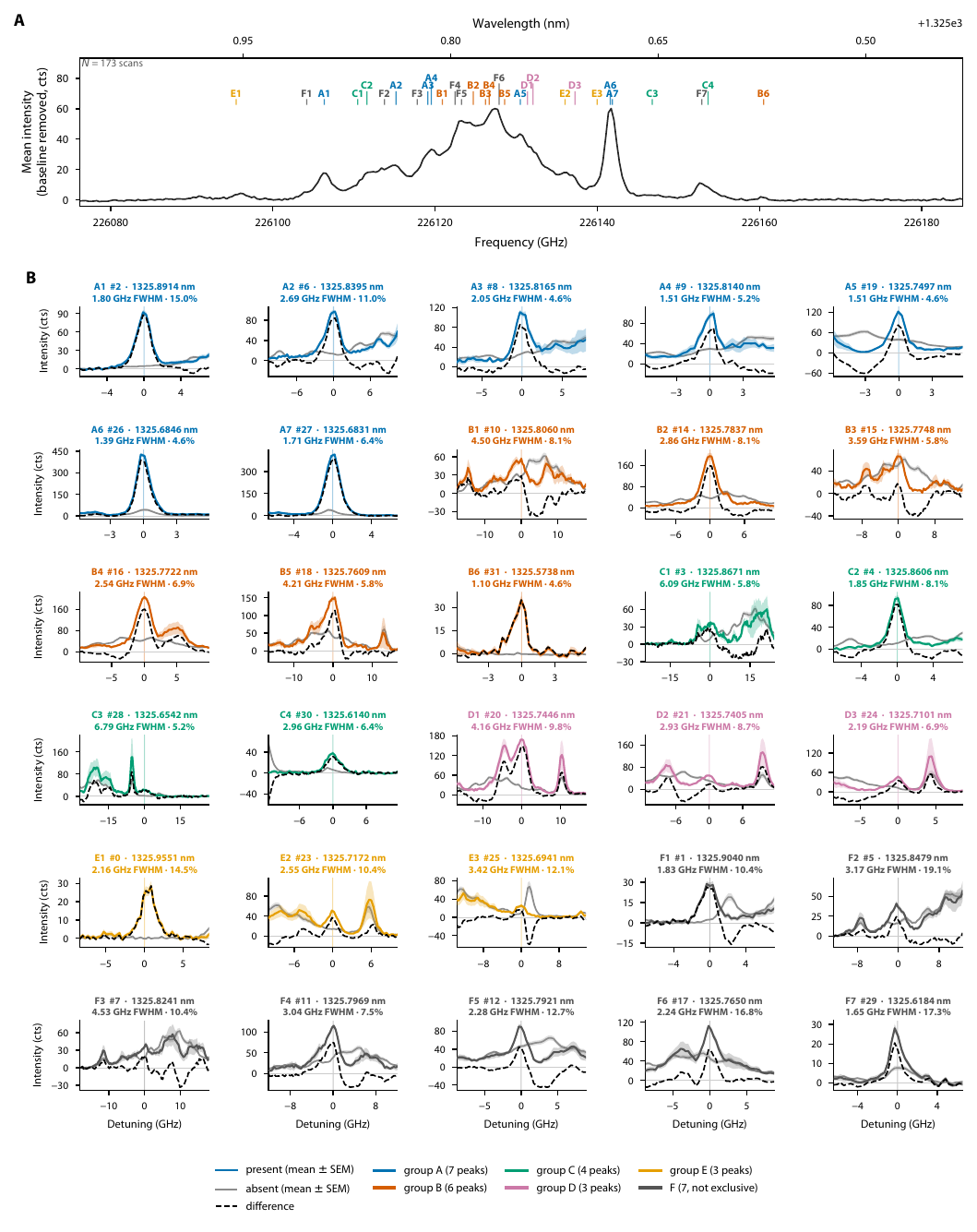}}%
  \caption{\textbf{Spectral features of Device A.} (\textbf{A}) Mean PLE spectrum over all $N=173$ scans with the baseline removed. (\textbf{B}) Mean spectrum for each feature. Groups A--E are maximal sets of pairwise mutually exclusive peaks while features F1--F7 do not belong to an exclusive set.}
  \label{fig:cluster_spectra_device_a}
\end{figure}

\begin{figure}[h]
  \makebox[\linewidth][c]{\includegraphics{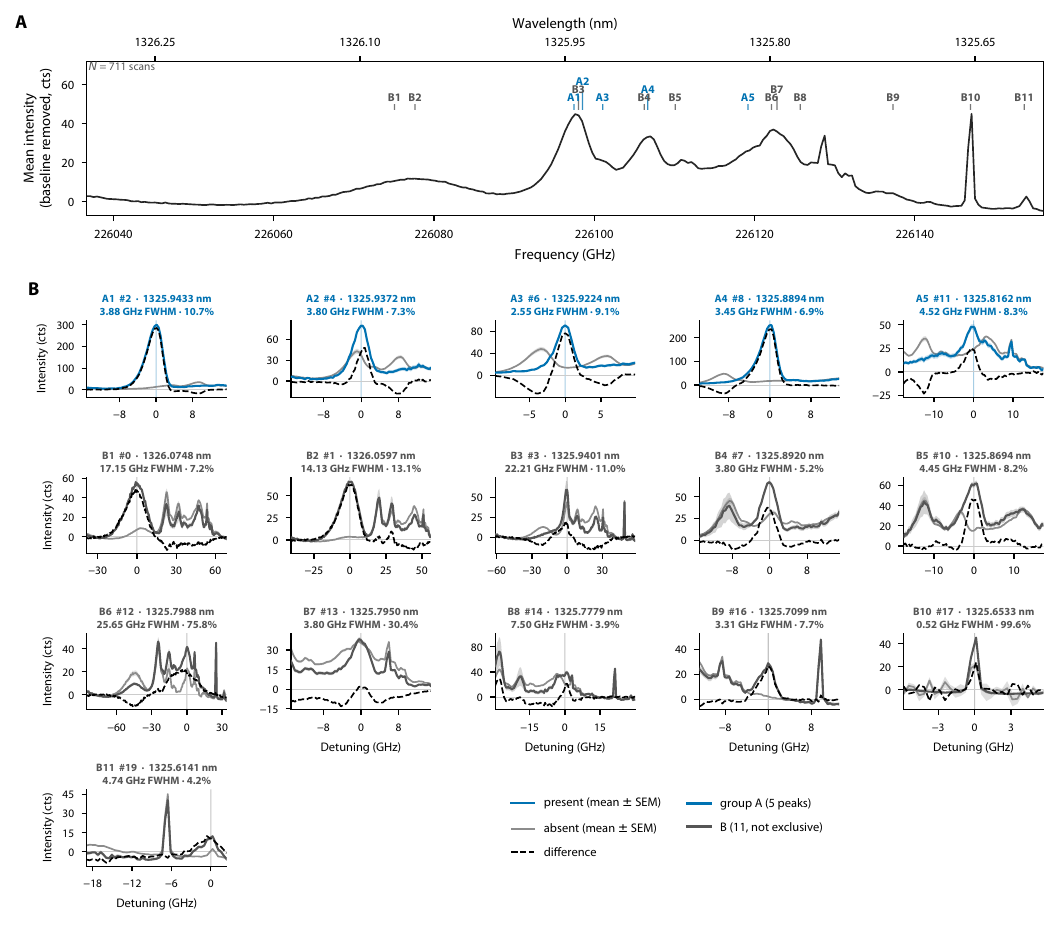}}%
  \caption{\textbf{Spectral features of Device B.} (\textbf{A}) Mean PLE spectrum over all $N=711$ scans with the baseline removed. (\textbf{B}) Mean spectrum for each feature. Group A is a maximal set of pairwise mutually exclusive peaks while features B1--B11 do not belong to an exclusive set.}
  \label{fig:cluster_spectra_device_b}
\end{figure}

\begin{figure}[h]
  \makebox[\linewidth][c]{\includegraphics{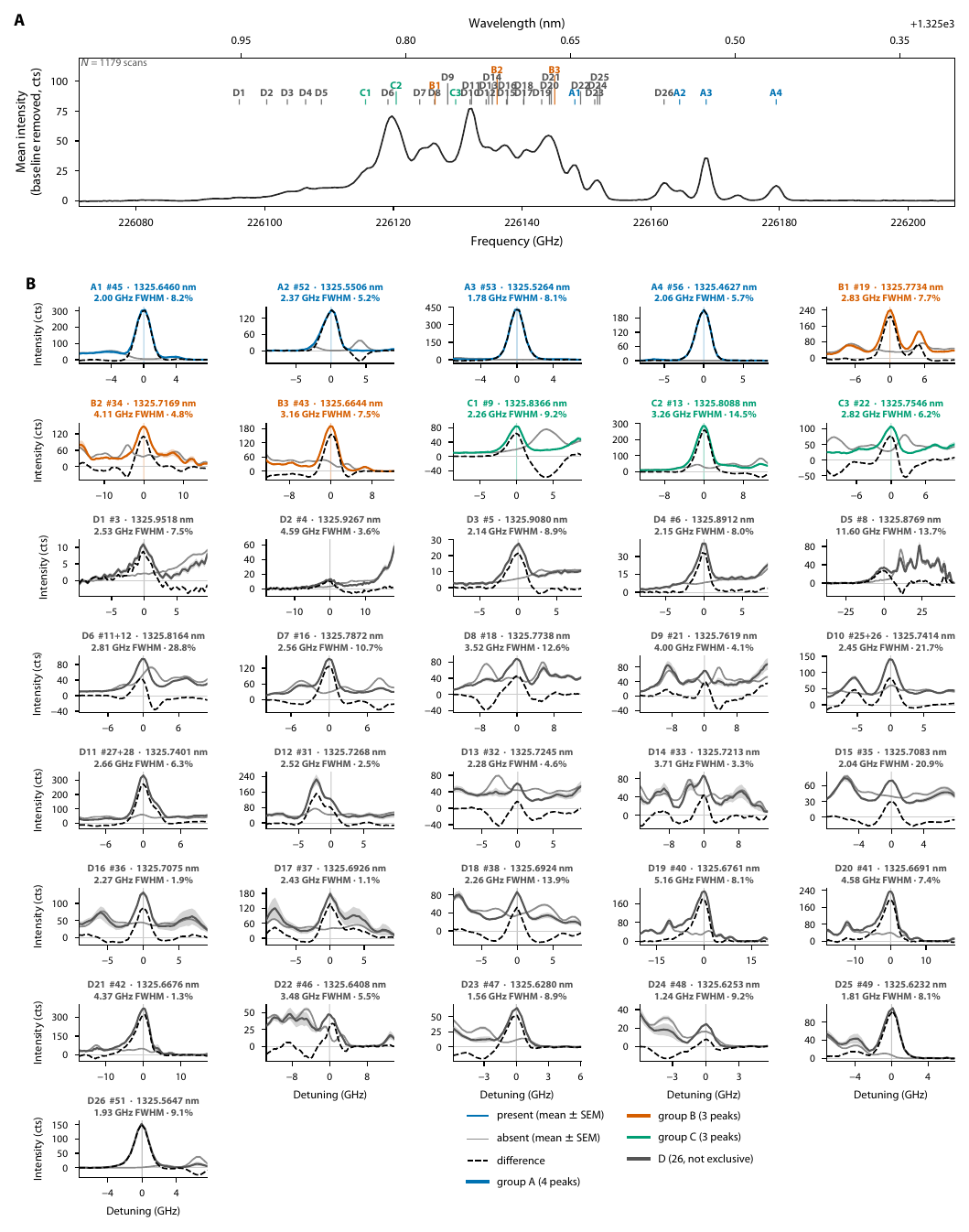}}%
  \caption{\textbf{Spectral features of Device C.} (\textbf{A}) Mean PLE spectrum over all $N=1179$ scans with the baseline removed. (\textbf{B}) Mean spectrum for each feature. Groups A--C are maximal sets of pairwise mutually exclusive peaks while features D1--D26 do not belong to an exclusive set.}
  \label{fig:cluster_spectra_device_c}
\end{figure}

\begin{figure}[h]
  \makebox[\linewidth][c]{\includegraphics{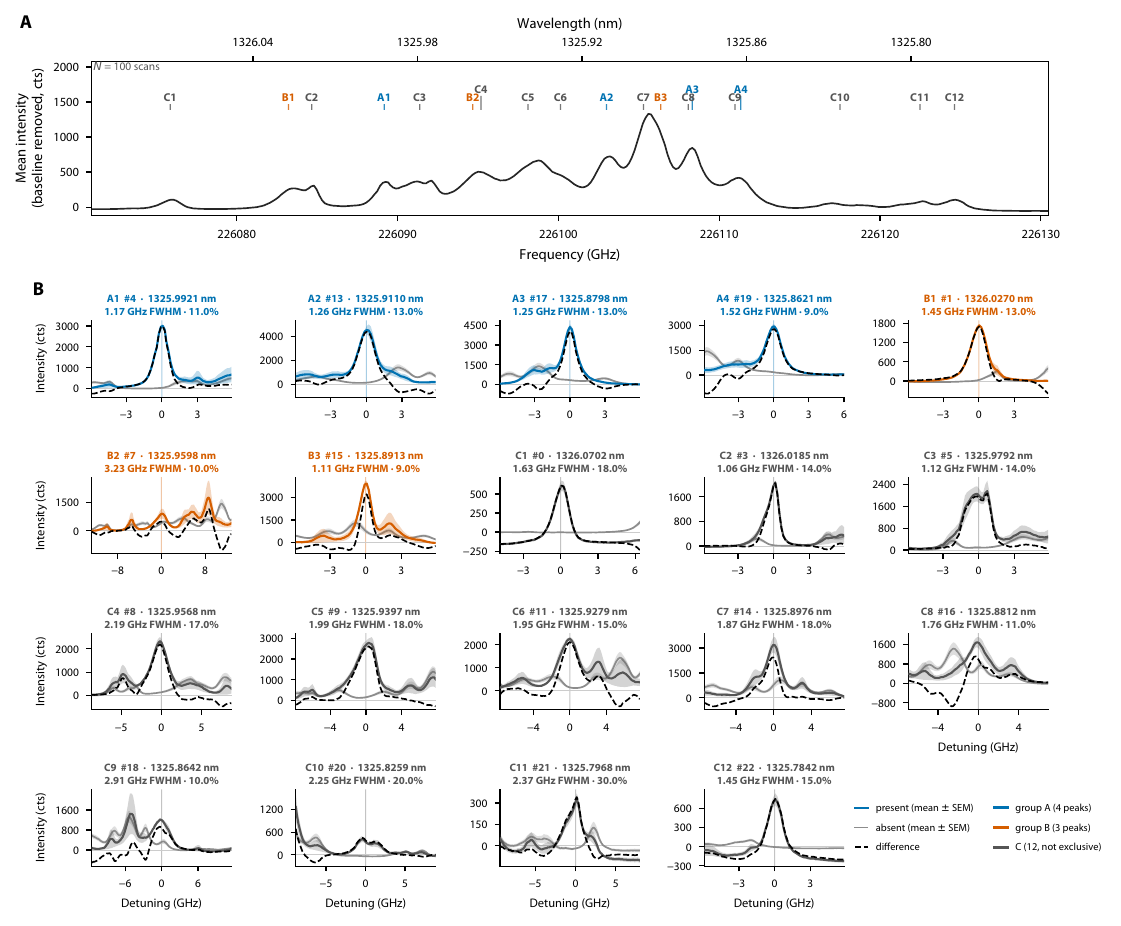}}%
  \caption{\textbf{Spectral features of Device D.} (\textbf{A}) Mean PLE spectrum over all $N=100$ scans with the baseline removed. (\textbf{B}) Mean spectrum for each feature. Groups A and B are maximal sets of pairwise mutually exclusive peaks while features C1--C12 do not belong to an exclusive set.}
  \label{fig:cluster_spectra_device_d}
\end{figure}

For each device we show two figures. The first is a set of spectra, with each spectral line identified by the analysis described in the Methods, which shows the full inventory of the recurring peaks in the device under repeated reconfiguration. These spectra (Figs.~\ref{fig:cluster_spectra_device_a},~\ref{fig:cluster_spectra_device_b},~\ref{fig:cluster_spectra_device_c}, and~\ref{fig:cluster_spectra_device_d}) are split into two panels. Panel \textbf{A} shows the mean PLE spectrum over all scans for that device, with the baseline removed. The centre of each tracked feature is marked and coloured by group. Panel \textbf{B} shows the mean spectrum for each feature in scans where it is present (coloured) and absent (grey), with shading showing the standard error of the mean across scans and the difference (dashed). The features are plotted against the detuning from the feature centre. Subtitles on each panel give the feature label, cluster, wavelength, FWHM linewidth, and probability of occurrence $P_\mathrm{occ}$. Feature labels are assigned per device and do not correspond to the peak labels in the main text.

\begin{figure}[h]
  \makebox[\linewidth][c]{\includegraphics{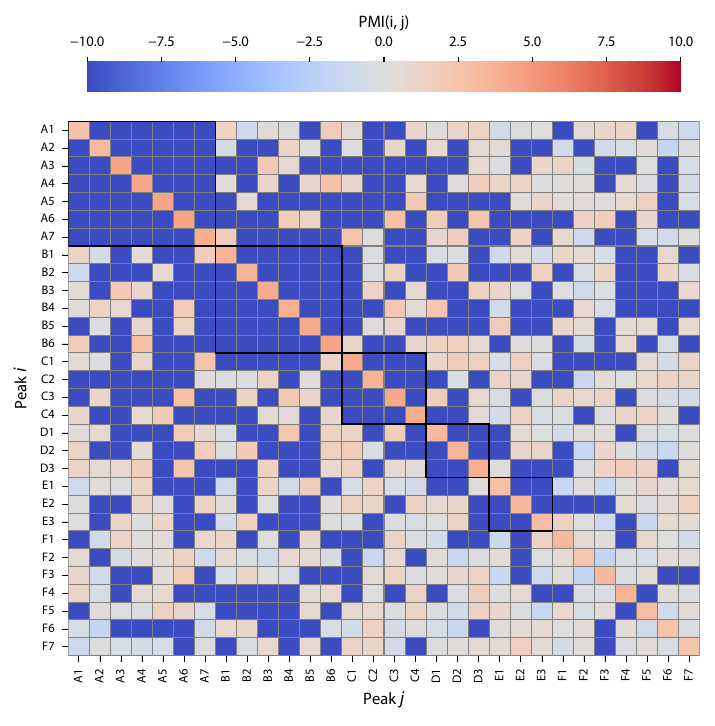}}%
  \caption{\textbf{Pointwise mutual information between spectral features of Device A.} $\mathrm{PMI}(x;y)$ [Eq.~\eqref{eq:pmi}] for every pair of features in Fig.~\ref{fig:cluster_spectra_device_a}, from $N=173$ scans.}
  \label{fig:pmi_device_a}
\end{figure}

\begin{figure}[h]
  \makebox[\linewidth][c]{\includegraphics{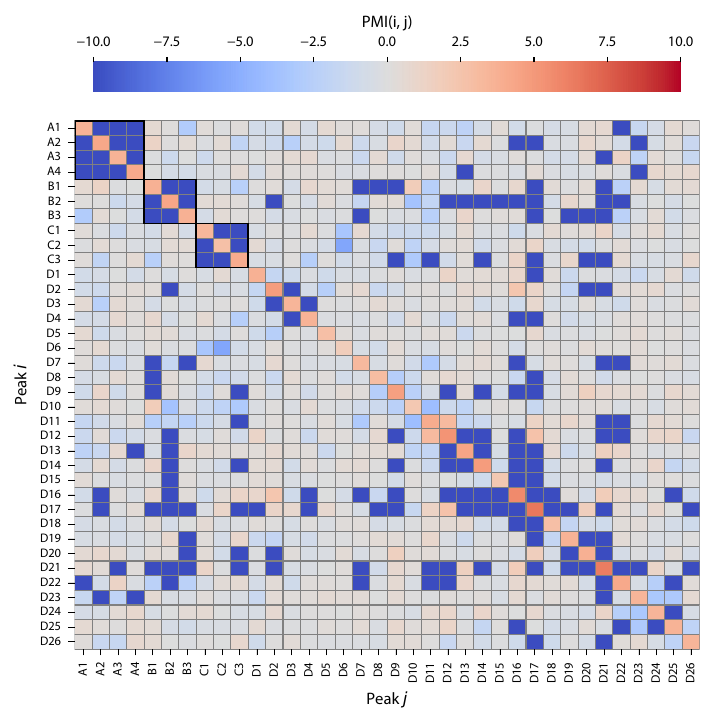}}%
  \caption{\textbf{Pointwise mutual information between spectral features of Device C.} $\mathrm{PMI}(x;y)$ [Eq.~\eqref{eq:pmi}] for every pair of features in Fig.~\ref{fig:cluster_spectra_device_c}, from $N=1179$ scans.}
  \label{fig:pmi_device_c}
\end{figure}

\begin{figure}[h]
  \makebox[\linewidth][c]{\includegraphics{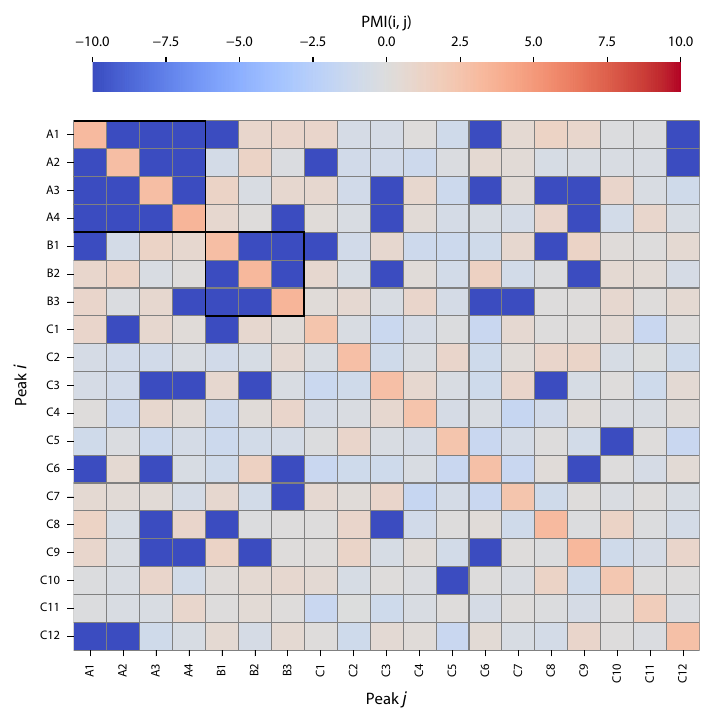}}%
  \caption{\textbf{Pointwise mutual information between spectral features of Device D.} $\mathrm{PMI}(x;y)$ [Eq.~\eqref{eq:pmi}] for every pair of features in Fig.~\ref{fig:cluster_spectra_device_d}, from $N=100$ scans.}
  \label{fig:pmi_device_d}
\end{figure}

The second figure (Figs.~\ref{fig:pmi_device_a},~\ref{fig:pmi_device_c},~\ref{fig:pmi_device_d}) shows the pointwise mutual information ($\mathrm{PMI}(x,y)$, Eq.~\eqref{eq:pmi}) between spectral features of a device, with lines ordered so that mutually exclusive groups appear grouped together. Blue indicates pairs that co-occur less often than expected for independent features, and red more often. The colour scale is clipped at $\pm10$, so pairs that are mutually exclusive ($\mathrm{PMI}=-\infty$) appear dark blue. Black outlines mark the mutually exclusive groups. Where a mutually exclusive group could be formed by selecting between inclusion of one of two features, which are not compatible with one another, the feature with greater self-information (diagonal entries which are closer to 0) is selected. Entries near zero indicate lines that appear independently and therefore belong to different centres.

The devices are: Device A, the full-etch ridge waveguide device reconfigured with the pulsed 520~nm laser, described in the main text (173 trials, Figs.~\ref{fig:cluster_spectra_device_a} and~\ref{fig:pmi_device_a}); Device B, the diode device used in the main text (711 trials, Fig.~\ref{fig:cluster_spectra_device_b}) with its PMI matrix appearing in Fig.~\ref{fig:reorientation_ple}C; Device C, a full-etch ridge waveguide, on a third distinct chip held at 2.5~K, under diode reconfiguration (1179 trials, Figs.~\ref{fig:cluster_spectra_device_c} and~\ref{fig:pmi_device_c}); Device D, a full-etch ridge waveguide device, on a fourth distinct chip held below 1.25~K, under laser reconfiguration (100 trials, Figs.~\ref{fig:cluster_spectra_device_d} and~\ref{fig:pmi_device_d}).

Each device measured produces a finite number of discrete repeatable ZPL frequencies rather than a continuum, as expected for a defect sampling a finite manifold of orientations in a fixed local strain field. One or more sets of peaks that are pairwise mutually exclusive are found within the full inventory of peaks for each device. The largest mutually exclusive sets are found for the brightest lines, as these peaks are more reliably detected, while poorly coupled orientations can appear dark.

\clearpage
\section{Additional mechanisms}
\label{supmat:alternative_mechanisms}

A spectral peak that disappears between measurements is not by itself evidence of reconfiguration. Both the laser and diode reconfiguration protocols inject free carriers, generate local electric fields, and raise the lattice temperature. This opens channels to dark states including: charge-state conversion~\cite{Dobinson2026Stark}, dissociation when the thermal energy exceeds a binding energy, and hydrogenation of the T centre to form (H-C-C-H)$_{\rm Si}$~\cite{Dhaliah2022}. Three channels are considered here. None of them accounts for the main observation of mutually exclusive peak sets with distinct $g_\mathrm{h}$ values within the set, but each may contribute to the transition statistics and to the measured $p_{\rm eq}=0.86(2)$ falling below 11/12.\\

\noindent\textit{Charge environment.} Injected carriers, from either a forward-biased p-i-n diode or above-band optical excitation, can fill traps that may remain stable between pulses, resulting in a static Stark shift between scans. This would be unlike the spectral diffusion observed to date, which is reconfigured dynamically and sampled comprehensively by the resonant PLE laser itself~\cite{Bowness2025}.\\

\noindent\textit{Electric fields.} Large electric fields shift the T centre emission frequency and can quench emission by charge-state conversion or field ionization of the weakly bound hole in the TX$_0$ excited state~\cite{Dobinson2026Stark}. Field ionization requires a large field during optical excitation, while here we measure the PLE spectrum at a sub-turn-on bias of $V_a=0.9$~V (Device B) to minimize the field across the intrinsic region.\\

\noindent\textit{Structural channels.} At elevated temperatures the centre may dissociate or be passivated by capturing a second hydrogen atom to form (H--C--C--H)$_{\rm Si}$~\cite{Dhaliah2022}. These mechanisms would result in the tracked peak being lost. Dissociation and reformation, or passivation and reactivation, at the same site would also act as reorientation pathways, but from DFT we expect these to have much higher barriers and a significantly lower $P_{0 \rightarrow 1}$.\\

These channels are constrained by the transition statistics rather than being excluded by them, as discussed in the main text. A channel that irreversibly changes the centre and removes it from the spectrum would appear as a departure with no following return, if there is no feasible mechanism for it to do so.
\end{document}